\documentclass[10pt,twocolumn,a4paper]{article}
\usepackage[T1]{fontenc}
\usepackage[utf8]{inputenc}
\usepackage{amsmath,amssymb}
\usepackage{graphicx}
\usepackage{booktabs}
\usepackage{enumitem}
\usepackage[a4paper,textwidth=510pt,columnsep=18pt,top=20mm,bottom=22mm]{geometry}
\usepackage[labelfont=bf,labelsep=period,font=small]{caption}
\usepackage{cite}
\usepackage[colorlinks=true,allcolors=blue]{hyperref}

\makeatletter
\renewcommand\@seccntformat[1]{\csname the#1\endcsname.\quad}
\renewcommand\@biblabel[1]{[#1]}
\renewcommand\section{\@startsection{section}{1}{\z@}{-2.5ex \@plus -1ex \@minus -.2ex}%
  {1.2ex \@plus .2ex}{\normalfont\normalsize\bfseries}}
\renewcommand\subsection{\@startsection{subsection}{2}{\z@}{-2.0ex \@plus -1ex \@minus -.2ex}%
  {0.8ex \@plus .2ex}{\normalfont\normalsize\bfseries}}
\makeatother

\newcommand{\jump}[1]{[\![#1]\!]}
\newcommand{\B}{\mathbf{B}}
\newcommand{\bv}{\mathbf{b}}
\newcommand{\av}{\mathbf{a}}
\newcommand{\nv}{\mathbf{n}}
\newcommand{\kv}{\mathbf{k}}
\newcommand{\dd}{\mathrm{d}}
\newcommand{\e}[1]{\times10^{#1}}
\newcommand{\T}{\mathsf{T}}
\newcommand{\sym}{\operatorname{sym}}
\newcommand{\ms}[1]{\mathsf{#1}}
\newcommand{\Bv}{\hat{\mathbf{B}}}
\newcommand{\bvac}{\hat{\mathbf{b}}}

\begin{document}

\twocolumn[{%
\begin{flushleft}
  {\LARGE\bfseries MIST: a unified 3D variational formulation for ideal and
tearing modes with perfectly conducting and resistive walls\par}
  \vspace{1.0em}
  {\large\bfseries Arunav Kumar\par}
  \vspace{0.4em}
  {\small Plasma Science and Fusion Center, Massachusetts Institute of Technology, Cambridge,
  MA 02139, United States of America\par}
\end{flushleft}
\vspace{0.6em}
\hfill\begin{minipage}{0.8\textwidth}
  {\bfseries Abstract}\par\vspace{0.4em}
  {\small The stability of a three-dimensional plasma equilibrium to perturbations which preserve magnetic topology, as well as to those which permit magnetic reconnection, is investigated within the framework of multi-region relaxed magnetohydrodynamics (MRxMHD). By confining the ideal constraint to a discrete set of magnetic surfaces, both ideal and tearing modes are described by MRxMHD variational energy principle. A new spectral-Galerkin method is developed for solving the resulting eigenvalue problem for stepped-pressure equilibria with a fixed and free boundary plasmas. In the latter case, it is shown that each mode stabilised by an ideal wall gives rise to a growing wall mode when the wall is made thin and resistive. The short-wavelength limit of the MRxMHD energy principle is also derived, giving an interface ballooning equation. Of particular interest are points at which the magnetic fields on either side of an interface are parallel, since a perturbation can then minimise the energy associated with bending both fields. A pressure jump in unfavourable curvature can consequently drive an instability localised about such points. Both formulations are implemented in MIST (MRxMHD for Ideal Stability and Tearing modes), an end-to-end differentiable code written in JAX. For the quasi-axisymmetric stellarator QAS3 carrying a net toroidal current, good agreement with the ideal MHD code TERPSICHORE is obtained for the radial structure of the \(2/1\) external kink at \(\beta=2.6\%\) and \(4.0\%\). As the pressure is raised from the vacuum state at zero net toroidal current, the first instability occurs at \(\beta\simeq0.9\%\) and takes the form of a \(3/1\) displacement of the plasma boundary. With further increase in pressure, the dominant instability changes from a non-reconnecting boundary deformation to internal tearing modes which open magnetic islands at rational surfaces.\par}
  \vspace{0.7em}
\end{minipage}
\vspace{2.0em}
}]

\section{Introduction}

In the design process of stellarator fusion power plant, one seeks to
maximize the pressure that can be sustained at a given magnetic
field strength~\cite{Schmitt2025}. At fixed temperature and
composition, the local D--T fusion power density scales as
$\beta^2 B^4$, and hence as $\beta^2$ at fixed field
strength~\cite{Wolf2019W7X}. Although the rotational transform
can be provided by external coils without consuming transformer
flux~\cite{Velasco2026}, its radial profile need not remain
fixed as the pressure is raised. The resistive decay of the
shielding currents induced by the developing bootstrap current
can cause rational surfaces to move even after the pressure
has become stationary~\cite{vanHam2025}. In Wendelstein~7-X
(W7-X), the evolution of the toroidal plasma current has been
observed to displace the divertor strike lines~\cite{Jakubowski2021}.
In low-shear discharges of the Large Helical Device (LHD),
rapid magnetic island growth has been observed following the
onset of a mode consistent with an ideal interchange
instability~\cite{Okamoto2021,TakemuraWatanabe2026}.
It is thus of interest to examine the stability of the
succession of equilibria encountered in approaching the
operating point of a stellarator reactor. 
Stability studies of Wendelstein 7-X
(optimized along the quasi-isodynamic principles)~\cite{Klinger2017, NUHRENBERG1986129,Wolf2019W7X} and the National Compact Stellarator Experiment (NCSX)~\cite{Zarnstorff2001} have relied on ideal MHD constrained codes that assume nested flux surfaces, such as
CAS3D~\cite{Schwab1993,Nuehrenberg2021} and TERPSICHORE~\cite{Anderson1990}.

A generalization of the ideal MHD energy principle
is obtained by relaxing the frozen-flux constraint everywhere
except on a discrete set of magnetic surfaces. This is the
basis of multi-region relaxed MHD
(MRxMHD)~\cite{BrunoLaurence1996,Hole2006,Hudson2012,Dewar2015}. The plasma is cut into nested regions that
are separated by ideal interfaces. In each region the field relaxes, in the sense of
Taylor~\cite{Taylor1974}, to a Beltrami field at uniform pressure and is free to reconnect; the pressure jumps
across the interfaces, and ideal MHD is recovered in the limit of many interfaces~\cite{Dennis2013}. The codes
SPEC~\cite{Hudson2012,Hudson2020} and SPECTRE~\cite{Balkovic2026} compute such equilibria.

An MRxMHD equilibrium is stable if the second variation of its energy $F$ at fixed helicity and fluxes is
positive for every normal displacement $\eta$ of the interfaces $S_j$~\cite{BFKK1958,Spies2001,Hole2007},
\begin{equation}\label{eq:principle}
  \delta^2F[\eta]=\frac12\sum_j\int_{S_j}\eta\,\mathcal H\eta\;\dd S>0 .
\end{equation}
The operator $\mathcal H$ describes both the ideal kink and pressure-driven modes of the
interfaces~\cite{Kumar2022} and the tearing modes that are resonant inside a
region~\cite{LoizuHudson2019,Kumar2021,Kumar2023}. Earlier studies used the Hessian within SPEC, which is restricted
to the limited Fourier resolutions ~\cite{Kumar2022,Kumar2021} and also limited to fixed boundary plasmas only. It has remained open how the vacuum and a
resistive wall enter the stability of a free-boundary equilibrium, which term carries the pressure drive, and
what sets a growth rate.

In this paper, we derive two formulations of Eqn.~\eqref{eq:principle} and implement them in the new code MIST
(MRxMHD Interface Stability):
\begin{enumerate}[leftmargin=*,label=(\roman*),itemsep=2pt]
\item \emph{Discretized second variation of the MRxMHD energy principle.} A spectral-Galerkin
  method~\cite{Canuto2006,KarniadakisSherwin2005} turns Eqn.~\eqref{eq:principle} into the matrix eigenvalue problem
  \begin{equation*}
    H\eta=\lambda M\eta ,
  \end{equation*}
  with the Hessian matrix $H$ and the inertial matrix $M$. The equilibrium is unstable if $\lambda<0$. The vacuum and
  an ideal or a thin resistive wall are included.
\item \emph{Short-wavelength limit of MRxMHD.} For an infinitesimal perturbation $\eta=A\,e^{im\Theta}$ that follows the
  field lines $\Theta=\text{const}$ of an interface, it is shown that Eqn.~\eqref{eq:principle} reduces to an ordinary differential
  equation for the envelope $A(\zeta)$ along the field line; the MRxMHD interface ballooning equation.
\end{enumerate}
 MIST is
written in JAX~\cite{JAX}, as are recent codes for stellarator optimization~\cite{DESC}, tokamak
transport~\cite{TORAX} and plasma control~\cite{POPSIM}, so that the eigenvalues can be differentiated with respect
to the equilibrium.

This paper is organized as follows. In Sections~\ref{sec:theory} and~\ref{sec:galerkin}, we describe the global MRxMHD model and its spectral-Galerkin discretization. In Section \ref{sec:short}, we derive the MRxMHD interface ballooning equation and it's computations. The code is verified
in section~\ref{sec:verification} and applied in section~\ref{sec:apps}. Section~\ref{sec:qas3} makes predictions for
the stellarator QAS3, and section~\ref{sec:conclusion} concludes. The Appendices~A and~B derive the $\mathbf{E}\times\mathbf{B}$
mass and summarize the computational wall clock times, respectively.

\section{Stability model}\label{sec:theory}

\subsection{Energy and equilibrium}
In units with $\mu_0=1$, the volume is divided into $N+1$ nested regions $V_i$, $i=0,\dots,N$, numbered from the
magnetic axis. The interface $S_j$, $j=1,\dots,N$, separates $V_{j-1}$ from $V_j$; its normal $\nv$
points outwards, and $\jump{f}=f_+-f_-$ is the jump from its inner to its outer side. The energy
is~\cite{Hudson2012,Dewar2015}
\begin{equation}\label{eq:F}
  F=\sum_{i=0}^{N}\left[\int_{V_i}\!\!\Big(\frac{B^2}{2}+\frac{p_i}{\gamma_a-1}\Big)\dd V
     -\frac{\mu_i}{2}(K_i-K_{i,0})\right]\!,
\end{equation}
where $\B=\nabla\times\mathbf A$ is the magnetic field, $p_i$ the uniform pressure, $\gamma_a$ the adiabatic index,
$K_i=\int_{V_i}\mathbf A\cdot\B\,\dd V$ the helicity, and $\mu_i$ the multiplier that holds $K_i$ at $K_{i,0}$. The
fluxes and $p_iV_i^{\gamma_a}$ of every region are fixed. Stationarity with respect to the field and to the
displacement $\eta$ of the interfaces along $\nv$ gives
\begin{gather}
  \nabla\times\B=\mu_i\B \ \ \text{in } V_i, \nonumber\\
  \B\cdot\nv=0,\quad \jump{p+\tfrac12B^2}=0 \ \ \text{on } S_j .\label{eq:eq}
\end{gather}
In a free-boundary equilibrium the outermost region is a vacuum, and $S_N$ is the plasma boundary.

\subsection{Second variation}
The second variation Eqn.~\eqref{eq:principle} is the work of the perturbed total pressure on the displaced interfaces,
\begin{equation}\label{eq:H}
  \mathcal{H}\eta=\jump{\B\cdot\bv}+D\,\eta+\jump{\delta p},\quad
  D=\jump{\nv\cdot(\B\cdot\nabla)\B} .
\end{equation}
The perturbed field $\bv$ obeys the linearized Beltrami equation, and the displaced interface remains a flux
surface,
\begin{gather}
  \nabla\times\bv=\mu_i\bv+\delta\mu_i\,\B \ \ \text{in } V_i, \nonumber\\
  \bv\cdot\nv=\nabla_s\cdot(\eta\,\B) \ \ \text{on } S_j ,\label{eq:b}
\end{gather}
where $\nabla_s\cdot$ is the surface divergence. The coefficient $D$ carries the pressure drive: for parallel fields
on both sides $D=-2\jump{p}\kappa_n$, where $\kappa_n$ is the normal curvature,
$\nv\cdot(\B\cdot\nabla)\B=B^2\kappa_n$. The term $\jump{\B\cdot\bv}$ is the magnetic energy of the regions. With
$\bv=\nabla\times\av$ and $\delta\mu_i=\delta p_i=0$,
\begin{gather}
  \delta^2F=\sum_iW_i+\frac12\sum_j\int_{S_j}D\,\eta^2\,\dd S, \nonumber\\
  W_i=\frac12\int_{V_i}\big(|\bv|^2-\mu_i\,\av\cdot\bv\big)\,\dd V , \nonumber\\
  \av_t=\eta_\mathrm{out}\,\nv_\mathrm{out}\times\B \ \ \text{on } \partial V_i ,\label{eq:W}
\end{gather}
where $W_i$ is taken at its stationary point in $\av$, $\av_t$ is the tangential part, and $\eta_\mathrm{out}$ is the
displacement along the outward normal $\nv_\mathrm{out}$ of the region. Equation Eqn.~\eqref{eq:b} constrains
$\bv\cdot\nv$ on the interfaces only. A resonant normal field inside a region opens an island, so that the same
operator describes ideal and tearing modes.

\subsection{Mode families and the Fourier window}\label{sec:families}
In an equilibrium with $N_\mathrm{fp}$ field periods the displacement is expanded as
\begin{equation}\label{eq:fourier}
  \eta=\sum_{m,\ell}\eta_{m\ell}\,e^{i(m\theta+n\zeta)},\qquad n=n_0+\ell N_\mathrm{fp},
\end{equation}
where $\theta$ and $\zeta$ are the poloidal and toroidal angles. Harmonics couple only if their $n$ differ by a
multiple of $N_\mathrm{fp}$, so that the modes split into independent families
$\nu=n_0\bmod N_\mathrm{fp}$~\cite{Schwab1993,Anderson1990}. A mode of the family $\nu$ changes by the phase
$2\pi\nu/N_\mathrm{fp}$ from one field period to the next. Integrals over the torus, such as the change $\delta V_i$
of a volume, therefore vanish for $\nu\ne0$,
\begin{equation}\label{eq:constraints}
  \delta V_i=\delta\mu_i=\delta p_i=0 ,
\end{equation}
and the response at fixed $\mu_i$ is the exact second variation at fixed helicity and fluxes.

In a stellarator symmetric equilibrium the family $\nu=0$ separates into two parities. Equation Eqn.~\eqref{eq:constraints}
also holds for the displacements $\propto\sin(m\theta+n\zeta)$, which are computed as the limit $n_0\to0$: the operator
is even in $n_0$, and its values at $n_0=0.01$ and $0.02$ are extrapolated to zero. The displacements
$\propto\cos(m\theta+n\zeta)$, which include the uniform one, change the volumes and the helicities. With $\delta K_i$ the
change of the helicity at fixed $\mu_i$ and fluxes, and $K_i'=\partial K_i/\partial\mu_i$, the conservation of $K_i$ and
$p_iV_i^{\gamma_a}$ gives
\begin{gather}
  \delta\mu_i=-\frac{\delta K_i}{K_i'},\qquad
  \delta p_i=-\gamma_a\,p_i\,\frac{\delta V_i}{V_i}, \label{eq:response}\\
  \delta^2F=\delta^2F\big|_{\mu,p}
  +\frac12\sum_i\left[\frac{(\delta K_i)^2}{2K_i'}
     +\gamma_a\,p_i\,\frac{(\delta V_i)^2}{V_i}\right]\!,\label{eq:cosine}
\end{gather}
where $\delta^2F|_{\mu,p}$ is Eqn.~\eqref{eq:W} and the sum extends over the plasma regions. Both new terms are stabilizing, since
$K_i'>0$ in the QAS3 and NCSX equilibria examined here, and couple only the two interfaces of a region. The cosines are
computed with the area mass Eqn.~\eqref{eq:area}.

The sum in Eqn.~\eqref{eq:fourier} is truncated to $L$ harmonics, the Fourier window. The modes of lowest energy bend
the field least, i.e.\ their dominant harmonics have $|n/m|$ close to the rotational transform $|\iota|$.

\subsection{Vacuum energy}\label{sec:vacuum}
In the vacuum $V_v$ outside the plasma boundary $S_b$ the perturbed field is $\bvac=\nabla\phi$ with
\begin{equation}\label{eq:laplace}
  \nabla^2\phi=0,\ \
  \nv\cdot\nabla\phi=\begin{cases}\nabla_s\cdot(\eta\Bv) & \text{on } S_b,\\ 0 & \text{on the wall},\end{cases}
\end{equation}
where $\Bv$ is the equilibrium vacuum field. Its energy is positive and stabilizing,
\begin{equation}\label{eq:Wv}
  W_v=\frac12\int_{V_v}|\nabla\phi|^2\,\dd V=\frac12\int_{S_b}\eta\,\Bv\cdot\nabla\phi\;\dd S ,
\end{equation}
as in the energy principle of ideal MHD~\cite{BFKK1958,Freidberg2014}. For a straight cylinder of radius $r_p$ with a
wall at radius $r_w$, a harmonic with wavevector $\kv$ and long axial wavelength has the energy per unit area
\begin{equation}\label{eq:Wcyl}
  \frac{r_p}{2|m|}\,\frac{1+(r_p/r_w)^{2|m|}}{1-(r_p/r_w)^{2|m|}}\,(\kv\cdot\Bv)^2|\eta|^2 .
\end{equation}
The wall thus acts mostly on modes of low $|m|$. No eigenvalue falls as the wall approaches the plasma.


\subsection{Inertia and the mass matrix}\label{sec:mass}
The sign of $\delta^2F$ decides stability, but a growth rate $\gamma$ requires a kinetic energy
$\frac12\gamma^2\langle\eta,\eta\rangle_M$. Three models of the mass are implemented in MIST:
\begin{enumerate}[leftmargin=*,label=(\roman*),itemsep=2pt]
\item \emph{Interface area},
  \begin{equation}\label{eq:area}
    \langle\eta,\eta\rangle_M=\sum_j\int_{S_j}\eta^2\,\dd S .
  \end{equation}
\item \emph{Incompressible flow} that is not tied to the field, with the density $\rho_i$ of each region,
  \begin{equation}\label{eq:flow}
    \langle\eta,\eta\rangle_M=\sum_i\rho_i\int_{V_i}|\nabla\chi|^2\,\dd V ,
  \end{equation}
  where $\nabla^2\chi=0$ and $\nv\cdot\nabla\chi=\eta$ on the faces.
\item \emph{${\bf E}\times {\bf B}$ drift}: the ideal Ohm's law holds across the field, while the parallel electric field is
  free, as relaxation requires,
  \begin{equation}\label{eq:exb}
    \langle\eta,\eta\rangle_M=\sum_i\rho_i\min_\psi\int_{V_i}\frac{|(\av+\nabla\psi)_\perp|^2}{B^2}\,\dd V ,
  \end{equation}
  where $\psi$ is the time integral of the electrostatic potential (appendix~\ref{app:exb}).
\end{enumerate}
The mass changes neither the number of negative eigenvalues nor the marginal point. The area mass gives the sign of
$\delta^2F$ only, whereas (ii) and (iii) give growth rates, $\gamma\tau_A=\sqrt{-\lambda}\,\tau_A$ with
$\tau_A=R_0/B_0$ for unit density on the axis. Here $R_0$ is the major radius and $B_0$ the root-mean-square field on
the innermost interface. The density is uniform or, for an isothermal plasma, follows the stepped pressure,
$\rho_i/\rho_0=p_i/p_0$. The flow along $\B$ is neglected in (iii).

\section{Spectral-Galerkin discretization}\label{sec:galerkin}
In this section, the implementation of MIST's global MRxMHD code is described. The equilibrium is read from SPEC or SPECTRE, the energy of
each region is reduced to a quadratic form in the potential on its faces, and the region energies are assembled into the
Hessian and the mass matrix.

\subsection{Coordinates and gauge}\label{sec:gauge}
The interfaces are read from SPEC or SPECTRE as Fourier series in cylindrical coordinates $(R,\zeta,Z)$, where $\zeta$ is
the geometric toroidal angle. The interface $S_j$ is the surface
\begin{gather}
  \mathbf x_j(\theta,\zeta)=R_j(\theta,\zeta)\,\mathbf e_R(\zeta)+Z_j(\theta,\zeta)\,\mathbf e_Z , \label{eq:surface}\\
  R_j=\sum_{m,n}\big[R^c_{j,mn}\cos(m\theta-n\zeta)+R^s_{j,mn}\sin(m\theta-n\zeta)\big] , \nonumber
\end{gather}
where $m\ge0$, $n$ runs over the multiples of $N_\mathrm{fp}$, and $Z_j$ has the same form with the coefficients $Z^c$ and
$Z^s$. The sign of $n$ is that of the equilibrium codes and is opposite to the sign in Eqn.~\eqref{eq:fourier}. A
stellarator-symmetric equilibrium has $R^s=Z^c=0$; the present version of MIST assumes this symmetry, and all matrices
below are then real. Each region is mapped to $s\in[0,1]$ by interpolating the Fourier coefficients $f_{mn}$ between its
faces,
\begin{equation}\label{eq:interp}
  f_{mn}(s)=f_{i,mn}+\varrho_m(s)\big(f_{i+1,mn}-f_{i,mn}\big),
\end{equation}
with $\varrho_m=s$ in an annular region. In the axis region $\varrho_m=s^{e_m}$, where $e_m=|m|$ for $m\ne0$ and $e_0=2$,
which is regular at the axis. The map has the metric $g_{ab}$, the Jacobian $J$ and the orientation
$\varsigma=\operatorname{sign}J$, and $J_S\,\dd\theta\,\dd\zeta$ is the area element of an interface. In the gauge
$a_\zeta=0$, with $a_\theta=\alpha(s)$ and $a_s=i\beta(s)$ for the $L$ harmonics of the window, the perturbed field
is
\begin{equation}\label{eq:gauge}
  Jb^s=-i\,\ms n\,\alpha,\quad Jb^\theta=-\ms n\,\beta,\quad Jb^\zeta=\alpha'+\ms m\,\beta ,
\end{equation}
where the prime now denotes $\dd/\dd s$ and the diagonal matrices $\ms m$ and $\ms n$ hold the mode numbers. The field
is divergence free for any $\alpha$ and $\beta$.

\subsection{Region energy}\label{sec:elim}
The energy $W_i$ of a region Eqn.~\eqref{eq:W} depends only on the displacements of its two faces, which fix the normal field
there. To obtain it, $\beta$ and then $\alpha$ are eliminated inside the region. The geometry enters through convolution
matrices $\ms f_{kl}=\hat f_{m_k-m_l,\,n_k-n_l}$, with $\hat f$ the fast Fourier transform of $f$:
$\ms J^{ab}$ of $Jh^{ab}$, $\ms E$ of $(g_{ss}-g_{sa}v^a)/J$ and $i\ms A_a$ of $v^a$, where $h^{ab}$ is the
inverse of the angular metric and $v^a=h^{ab}g_{bs}$. The function $\beta$ and the angular components of $\bv$ enter
without radial derivatives and are eliminated at every radius, which leaves a quadratic form in $\alpha$,
\begin{gather}
  2W=\int_0^1\big[\alpha'^{\T}\ms Q_{11}\alpha'+2\,\alpha'^{\T}\ms Q_{10}\alpha
      +\alpha^{\T}\ms Q_{00}\alpha\big]\dd s, \label{eq:Q}\\
  \ms Q_{11}=\varsigma\ms X^{-1},\qquad \ms Q_{10}=\varsigma\ms X^{-1}\ms F, \nonumber\\
  \ms Q_{00}=\varsigma\big[\ms n\ms E\ms n+\mu(\ms A_\theta\ms n-\ms n\ms A_\theta)
      -\mu^2\ms J^{\theta\theta}+\ms F^{\T}\ms X^{-1}\ms F\big], \nonumber
\end{gather}
with $\ms c=\ms m\ms n^{-1}$ and
\begin{gather}
  \ms X=\ms J^{\zeta\zeta}+\ms J^{\theta\zeta}\ms c+\ms c\,\ms J^{\theta\zeta}+\ms c\,\ms J^{\theta\theta}\ms c, \nonumber\\
  \ms F=(\ms c\,\ms A_\theta+\ms A_\zeta)\,\ms n-\mu\,(\ms J^{\theta\zeta}+\ms c\,\ms J^{\theta\theta}). \label{eq:elim}
\end{gather}
Here $\ms Q_{11}$ is the energy of the tangential field, $\ms n\ms E\ms n$ that of the normal flux, and the terms in
$\mu$ arise from the parallel current.

The potential $\alpha(s)$ is expanded in piecewise polynomials. An element $x\in[-1,1]$ of order $q$ carries the two
linear vertex functions and the integrated Legendre polynomials~\cite{KarniadakisSherwin2005}
\begin{equation}\label{eq:legendre}
  \varphi_k(x)=\frac{P_k(x)-P_{k-2}(x)}{\sqrt{2(2k-1)}},\qquad 2\le k\le q .
\end{equation}
The element at the magnetic axis carries functions with the regular behaviour $\alpha\propto s^{e_m}$, built from
Jacobi polynomials~\cite{BoydYu2011},
\begin{equation}\label{eq:zernike}
  Z_k\propto s^{e_m}(1-s^2)\,P_k^{(1,e_m)}(2s^2-1) ,
\end{equation}
together with $s^{e_m}$, which carries the face value.

Elimination of the interior coefficients leaves the energy as a function of the potentials on the two faces, which
the displacement fixes,
\begin{equation}\label{eq:face}
  \alpha=\ms T\eta,\qquad \ms T=-\ms n^{-1}(\ms m\,\ms C_\theta+\ms n\,\ms C_\zeta),
\end{equation}
where $\ms C_\theta$ and $\ms C_\zeta$ are the convolution matrices of $\varsigma J_SB^\theta$ and
$\varsigma J_SB^\zeta$. The energy of region $i$ is then
\begin{equation}\label{eq:R}
  2W_i=\begin{pmatrix}\eta_i\\ \eta_{i+1}\end{pmatrix}^{\!\T}
  \begin{pmatrix}\ms R^{(i)}_{00}&\ms R^{(i)}_{01}\\ \ms R^{(i)\T}_{01}&\ms R^{(i)}_{11}\end{pmatrix}
  \begin{pmatrix}\eta_i\\ \eta_{i+1}\end{pmatrix}.
\end{equation}
The diagonal blocks include the surface terms $\mp\mu\varsigma\ms G$, $\ms G=-\sym(\ms C_\theta\ms T)$ with
$\sym\ms Y=\frac12(\ms Y+\ms Y^{\T})$, on the inner and the outer face, which arise from the gauge transformation to $a_\zeta=0$.

\subsection{Matrix eigenvalue problem}\label{sec:eig}
With $\ms U_j$ the convolution matrix of $J_SD$ on $S_j$, the eigenvalue problem is
\begin{gather}
  H\eta=\lambda M\eta, \label{eq:eig}\\
  H_{j,j}=\ms R^{(j)}_{00}+\ms R^{(j-1)}_{11}+\ms U_j,\quad
  H_{j,j+1}=\ms R^{(j)}_{01}=H_{j+1,j}^{\T} , \nonumber
\end{gather}
where $\eta$ holds the $NL$ coefficients of the interfaces. The part $H_\mathrm{curv}=\operatorname{diag}(\ms U_j)$ is the
curvature term and $H_\mathrm{bend}=H-H_\mathrm{curv}$ the energy of the perturbed field. The matrix $H$ is symmetric and block tridiagonal at every
resolution, since a quadratic form is discretized and an ideal interface screens the regions beyond it. The vacuum is
a region with $\mu=0$ in which $\alpha=0$ on the wall at $s=w$, where $w=1$ is the edge of the computational domain. It
adds one positive block to the plasma boundary,
\begin{equation}\label{eq:vacblock}
  2W_v=\eta_N^{\T}\,\ms T_b^{\T}\ms S^{(v)}_{00}\ms T_b\,\eta_N ,
\end{equation}
where $\ms T_b$ is the face map Eqn.~\eqref{eq:face} with the vacuum field and $\ms S^{(v)}_{00}$ the energy matrix of the
vacuum in terms of the potential on $S_b$; ideal MHD codes obtain the same response from a Green's
function~\cite{Chance1997}. The mass matrices follow from Eqn.~\eqref{eq:area}--\eqref{eq:exb} and are symmetric positive
definite.

\subsection{Thin resistive wall}\label{sec:rwm}
A wall at $s=w$ with conductivity $\sigma$ and thickness $d$ carries the flux potential $\alpha_w$ as an additional
unknown, with vacuum on both sides and an ideal wall at $s=1$. The energy of $(\eta,\alpha_w)$ has the matrix
\begin{equation}\label{eq:K}
  \ms K=\begin{pmatrix}H&\ms K_{bw}\\ \ms K_{bw}^{\T}&\ms K_{ww}\end{pmatrix},
\end{equation}
where $H$ is the Hessian with an ideal wall at $s=w$. The jump $\kappa_w=\jump{\phi}$ across the wall is the stream
function of the wall current, and Ohm's and Faraday's laws give
\begin{equation}\label{eq:rwm}
  \gamma\,\bv\cdot\nv=-\frac{1}{\sigma d}\,\nabla_s^2\kappa_w ,
\end{equation}
where $\nabla_s^2$ is the surface Laplacian. On the time scale of the wall the plasma remains in balance,
$H\eta+\ms K_{bw}\alpha_w=0$, so that
\begin{gather}
  \gamma\,\sigma d\;\alpha_w=-\big(\ms n^{-1}\ms L_s\ms n^{-1}\big)\,\ms S_w\,\alpha_w, \nonumber\\
  \ms S_w=\ms K_{ww}-\ms K_{bw}^{\T}H^{-1}\ms K_{bw} ,\label{eq:rates}
\end{gather}
where $\ms L_s$ is the stiffness matrix of $-\nabla_s^2$. Since $\ms L_s$ is positive definite and $\ms S_w$ symmetric,
every $\gamma$ is real. With $n_-$ the number of negative eigenvalues of the Hessian, the number of growing wall modes is
\begin{equation}\label{eq:count}
  \#\{\gamma>0\}=n_-(\text{wall removed})-n_-(\text{wall ideal}),
\end{equation}
i.e.\ one for each mode that the ideal wall stabilizes, as in tokamak
theory~\cite{HaneyFreidberg1989,ChuOkabayashi2010}. In units with $\mu_0=1$ the normalized rate $\gamma\,\sigma d$ is an inverse length. The ordering requires the plasma to be
stable with an ideal wall at $w$; otherwise the plasma moves on the Alfv\'en time and Eqn.~\eqref{eq:rates} describes only the modes that
are tied to the wall.

\section{Short-wavelength limit: the interface ballooning formalism}\label{sec:short}
For a wavelength that is short compared with the scale of the equilibrium, the response of a region is known in
closed form. 

To derive the formalism, let $u$ be the distance from the interface along $\nv$, $\kv$ a tangential wavevector with
$k=|\kv|$, $\mathbf e_k=\kv/k$ and $\mathbf e_t=\nv\times\mathbf e_k$. For $\bv\propto e^{i\kv\cdot\mathbf r}$,
\eqref{eq:b} becomes
\begin{gather}
  \frac{\dd^2\bv}{\dd u^2}=(k^2-\mu^2)\,\bv, \nonumber\\
  b_k=\frac ik\,\frac{\dd b_n}{\dd u},\qquad b_t=-\frac{i\mu}{k}\,b_n .\label{eq:local}
\end{gather}
The neighbouring interfaces, at the normal distances $\Delta_\pm$ on the outer ($+$) and the inner ($-$) side, are held
fixed. For $k\gg|\mu|$, \eqref{eq:H} then has the local eigenvalue
\begin{align}
  \lambda(\kv)={}&\sum_\pm c_\pm\frac{(\kv\cdot\B_\pm)^2}{k}
     +\jump{\mu\,(\B\cdot\mathbf e_t)(\B\cdot\mathbf e_k)}+D, \nonumber\\
  c_\pm={}&\coth(k\,\Delta_\pm) ,\label{eq:symbol}
\end{align}
i.e.\ the sum of the field-line bending, the parallel current and the pressure drive. Only the bending grows with
$k$, so that the modes of lowest energy follow the field, as ballooning modes do in ideal MHD~\cite{CHT1978}.

Let $\Theta$ label the field lines of the inner side. For a field-aligned perturbation with a slowly varying
envelope,
\begin{equation}\label{eq:ansatz}
  \eta=A(\zeta)\,e^{im\Theta},\quad \B_-\cdot\nabla\Theta=0,\quad \kv=m\nabla\Theta,
\end{equation}
the flux condition Eqn.~\eqref{eq:b} gives $\bv\cdot\nv=i\,U_\pm e^{im\Theta}$ with
\begin{align}
  U_-&=-i\,(B_-^\zeta A'+\Gamma_-A), \nonumber\\
  U_+&=m\Lambda A-i\,(B_+^\zeta A'+\Gamma_+A), \label{eq:U}\\
  \Lambda&=\B_+\cdot\nabla\Theta,\qquad \Gamma_\pm=\nabla_s\cdot\B_\pm , \nonumber
\end{align}
where the prime denotes $\dd/\dd\zeta$ along the line, $\Lambda$ is the misalignment of the fields on the two sides
and $\Gamma_\pm$ the convergence of their flux tubes. With the area element $J_\Theta\,\dd\Theta\,\dd\zeta$ and
$B_{t\pm}=\B_\pm\cdot\mathbf e_t$, the energy per unit area is
\begin{align}
  \lambda_m={}&\min_A\frac{\int J_\Theta\,\mathcal W\,\dd\zeta}{\int J_\Theta\,|A|^2\,\dd\zeta},
     \qquad k=m|\nabla\Theta|, \label{eq:rayleigh}\\
  \mathcal W={}&\sum_\pm\frac{c_\pm|U_\pm|^2}{k}+D\,|A|^2
     +\frac1k\,\mathrm{Re}\big(A^*\jump{\mu B_tU}\big) .\nonumber
\end{align}
Its stationary point is the interface ballooning equation
\begin{equation}\label{eq:balloon}
  -(\mathcal PA')'-i\big(\mathcal CA'+\tfrac12\mathcal C'A\big)+\mathcal QA=\lambda_mJ_\Theta A ,
\end{equation}
with $A=0$ at both ends of the line and the coefficients
\begin{align}
  \mathcal P={}&\frac{J_\Theta}{k}\sum_\pm c_\pm(B_\pm^\zeta)^2, \nonumber\\
  \mathcal C={}&\frac{J_\Theta}{k}\Big(2c_+m\Lambda B_+^\zeta+\jump{\mu B_tB^\zeta}\Big), \nonumber\\
  \mathcal Q={}&J_\Theta D+\frac{J_\Theta}{k}\Big(c_+m^2\Lambda^2+m\Lambda\,\mu_+B_{t+}
     +\sum_\pm c_\pm\Gamma_\pm^2\Big) \nonumber\\
    &-\Big(\frac{J_\Theta}{k}\sum_\pm c_\pm B_\pm^\zeta\Gamma_\pm\Big)' .\label{eq:PCQ}
\end{align}
The bending along the line falls as $1/m$, the misalignment energy grows as $m$ wherever $\Lambda\ne0$, and $D$ does
not depend on $m$.
Where $D<0$, i.e.\ where a pressure step meets unfavourable curvature, $\lambda_m$ can therefore be negative at mode
numbers above the Fourier window of a global calculation. Equation Eqn.~\eqref{eq:rayleigh} is discretized by linear
finite elements along the line, which gives a tridiagonal eigenvalue problem for each $m$; the computation of the
field line, of the coefficients and of the limit $m\to\infty$ is described in section~\ref{sec:balnum}. The motion of the
neighbouring interfaces is neglected, and so is the contribution of $A'$ to the wavenumber $k$, which requires the fields
on the two sides of the interface to be nearly parallel; for a mode localized at a zero of $\Lambda$ this contribution
vanishes as $m\to\infty$.

Because the perturbation follows the field lines, the toroidal mode number scales as $|n| \approx |\iota|\, m$, so $m \to \infty$ is simultaneously the high-$n$ limit at fixed $N$. The asymptotic behaviour of $\lambda_m$ follows directly by casting \eqref{eq:balloon} into a real one-dimensional Schr\"odinger equation. Eliminating the first-derivative term via the phase transformation
\begin{equation}
  A(\zeta) = \tilde{A}(\zeta)\exp\!\left(-\frac{i}{2}\int^{\zeta}\frac{\mathcal{C}}{\mathcal{P}}\,d\zeta'\right)
\end{equation}
yields
\begin{equation}
  \begin{gathered}
  -(\mathcal{P}\tilde{A}')' + J_\Theta \mathcal{V}_{\mathrm{eff}}\tilde{A} = \lambda_m J_\Theta \tilde{A},\\
  \mathcal{V}_{\mathrm{eff}} = \frac{1}{J_\Theta}\left(\mathcal{Q} - \frac{\mathcal{C}^2}{4\mathcal{P}}\right).
  \end{gathered}
\end{equation}
Physically, the phase shift rotates the local wavevector from the direction perpendicular to $\mathbf{B}_-$ towards the direction perpendicular to $\mathbf{B}_+$, up to the optimal balance between the two. As $m \to \infty$ (with $k = m|\nabla\Theta| \to \infty$ and $c_\pm \to 1$), the kinetic coefficient scales as $\mathcal{P}/J_\Theta = \mathcal{P}_0/m$ with $\mathcal{P}_0 = [(B_-^\zeta)^2 + (B_+^\zeta)^2]/|\nabla\Theta|$, while the effective potential expands as
\begin{equation}
  \mathcal{V}_{\mathrm{eff}}(\zeta) = m \mathcal{V}_1(\zeta) + D(\zeta) + \mathcal{V}_0(\zeta) + O(m^{-1}),
\end{equation}
where
\begin{equation}
  \begin{gathered}
  \mathcal{V}_1 = \frac{(B_-^\zeta)^2 \Lambda^2}{|\nabla\Theta|\bigl[(B_-^\zeta)^2 + (B_+^\zeta)^2\bigr]},\\
  \mathcal{V}_0 = \frac{\Lambda B_-^\zeta\bigl(\mu_+ B_{t+} B_-^\zeta + \mu_- B_{t-} B_+^\zeta\bigr)}{|\nabla\Theta|\bigl[(B_-^\zeta)^2 + (B_+^\zeta)^2\bigr]}.
  \end{gathered}
\end{equation}
Since the kinetic term vanishes as $m^{-1}$ (the semiclassical limit of the Schr\"odinger equation), three regimes emerge as $m \to \infty$:
\begin{enumerate}
  \item[(i)] \emph{Nonzero misalignment everywhere ($\Lambda \neq 0$ along the line).} The $O(m)$ barrier dominates and $\lambda_m \sim m\min_\zeta \mathcal{V}_1(\zeta) \to +\infty$, so the interface is stabilized at sufficiently high mode number.
  \item[(ii)] \emph{Parallel fields ($\Lambda \equiv 0$).} Both $\mathcal{V}_1$ and $\mathcal{V}_0$ vanish; the ground state localizes to width $\Delta\zeta \sim m^{-1/4}$ around the minimum of $D$, giving $\lambda_m \to \min_\zeta D(\zeta) = \min_\zeta(-2\jump{p}\kappa_n)$.
  \item[(iii)] \emph{Isolated simple zeros ($\Lambda(\zeta_0) = 0$, $\Lambda'(\zeta_0) \neq 0$).} Along a three-dimensional field line where the misalignment changes sign, $\mathcal{V}_0(\zeta_0) = 0$ and the leading-order Schr\"odinger equation in the rescaled coordinate $y = m^{1/2}(\zeta - \zeta_0)$ reduces to a quantum harmonic oscillator,
  \begin{equation}
    -\mathcal{P}_0(\zeta_0)\frac{d^2\tilde{A}}{dy^2} + \bigl[D(\zeta_0) + \tfrac12\mathcal{V}_1''(\zeta_0)\,y^2\bigr]\tilde{A} = \lambda_\infty \tilde{A},
  \end{equation}
  with $\tfrac12\mathcal{V}_1'' = (B_-^\zeta\Lambda')^2 / \{|\nabla\Theta|[(B_-^\zeta)^2 + (B_+^\zeta)^2]\}$. The factor $(B_-^\zeta)^2 + (B_+^\zeta)^2$ cancels in the zero-point energy $(\tfrac12\mathcal{V}_1''\mathcal{P}_0)^{1/2}$, leaving the finite asymptotic limit
  \begin{equation}\label{eq:highn}
    \lambda_m \longrightarrow \min_{\Lambda(\zeta_0)=0}\left(D(\zeta_0) + \frac{|B_-^\zeta\Lambda'(\zeta_0)|}{|\nabla\Theta(\zeta_0)|}\right).
  \end{equation}
\end{enumerate}

This short-wavelength limit holds at fixed $N$ in the regime $k\Delta_\pm \gg 1$, where neighbouring interfaces decouple. It does not, however, commute with the continuum ideal-MHD ballooning limit ($N \to \infty$ first, $1/a \ll k \ll 1/\Delta_\pm$ with the minor radius $a$) \cite{CHT1978,Dewar1983,Sanchez2000}, in which many interfaces move coherently so that geodesic curvature and integrated local magnetic shear govern stability.

\subsection{Solution of the interface ballooning equation}\label{sec:balnum}
We now describe numerical computation of the interface ballooning equation Eqn.~\eqref{eq:balloon}. The equation is
particular to MRxMHD and differs from the ballooning equation of ideal MHD~\cite{CHT1978,Dewar1983} in three respects,
which determine its numerical solution. First, the mode lives on one interface, a surface, so that there is no radial
structure to resolve and the equation is a single ordinary differential equation along a field line. Second, the fields
on the two sides of an interface have different field lines. No flux coordinates are common to both sides, and the
magnetic shear of ideal MHD is replaced by the misalignment $\Lambda$ of the two fields, which is bounded along the line;
the coefficients have no secular terms, and the line is simply cut at a finite length. Third, the drive is the pressure
jump in $D$ and not a pressure gradient.

We work in the coordinates $(\theta,\zeta)$ of the interface Eqn.~\eqref{eq:surface}: $\zeta$ is the geometric toroidal
angle and $\theta$ the poloidal angle of SPEC or SPECTRE, which is not a straight-field-line angle for either side.
$B_\pm^\theta$ and $B_\pm^\zeta$ are the contravariant components of the two fields in these coordinates, obtained from
the covariant components of the equilibrium file with the metric of the surface. No magnetic coordinates are
constructed; the label $\Theta$ of the inner-side field lines is integrated along each line instead. Stellarator
symmetry is not used in this section, in contrast to the Galerkin operator: the cosine and the sine coefficients of
the surfaces and of the fields are all kept, and the envelope $A$ is complex in any case. The equilibria examined
below are stellarator symmetric.

The equation is solved on one field line of the inner side at a time. On the interface the fields have the pitch
$\varpi_\pm=B_\pm^\theta/B_\pm^\zeta$. The line through $(\theta_0,\zeta_0)$ and the derivative
$X=\partial\theta/\partial\Theta$ of its position with respect to the label $\Theta$ follow from
\begin{equation}\label{eq:line}
  \frac{\dd\theta}{\dd\zeta}=\varpi_-,\qquad \frac{\dd X}{\dd\zeta}=\frac{\partial\varpi_-}{\partial\theta}\,X,\qquad X(\zeta_0)=1,
\end{equation}
which are integrated from $\zeta_0$ in both directions by a fourth-order Runge--Kutta scheme. With the area element
$J_S\,\dd\theta\,\dd\zeta$ of the interface, the quantities of Eqn.~\eqref{eq:ansatz}--\eqref{eq:rayleigh} are
\begin{gather}
  \nabla\Theta=\frac{\nabla\theta-\varpi_-\nabla\zeta}{X},\qquad J_\Theta=XJ_S, \nonumber\\
  \Lambda=\frac{B_+^\zeta(\varpi_+-\varpi_-)}{X},\qquad \Delta_\pm=\frac{|J_\pm|}{J_S}, \nonumber\\
  \Gamma_\pm=\frac{1}{J_S}\Big[\frac{\partial(J_SB_\pm^\theta)}{\partial\theta}
            +\frac{\partial(J_SB_\pm^\zeta)}{\partial\zeta}\Big] ,\label{eq:linecoef}
\end{gather}
where $|\nabla\Theta|$ is taken with the metric of the surface and $J_\pm$ is the Jacobian of the
coordinates Eqn.~\eqref{eq:interp} of the region on either side. The radial coordinate lines join the two faces of a region
at fixed angles, so that $\Delta_\pm$ is the normal distance to the neighbouring interface; in the region that contains
the axis $c_-=1$. The fields $\B_\pm$ on the interface are those of the equilibrium file, and the derivatives
in Eqn.~\eqref{eq:line} and Eqn.~\eqref{eq:linecoef} are taken by automatic differentiation.

The line extends over a given number of field periods and is divided into cells of equal length $h$ in $\zeta$. The
envelope is piecewise linear with $A=0$ at both ends. In the cell between the nodes $i$ and $i+1$ the
integrand of Eqn.~\eqref{eq:rayleigh} is evaluated at the midpoint with
\begin{equation}\label{eq:cell}
  A'=\frac{A_{i+1}-A_i}{h},\qquad A=\frac{A_i+A_{i+1}}{2},
\end{equation}
and the norm is lumped at the nodes, which gives
\begin{equation}\label{eq:baldisc}
  \ms K(m)\,\ms a=\lambda_m\,\ms N\,\ms a
\end{equation}
with a Hermitian tridiagonal $\ms K$ and a diagonal $\ms N$. A diagonal matrix of phases makes $\ms K$ real, and its lowest
eigenvalue costs a number of operations proportional to the number of nodes. For each $m$ the lowest $\lambda_m$ of
several field lines is taken. The envelope narrows as $m^{-1/2}$ around a zero of $\Lambda$, so that the number of nodes
per field period must grow with $m$; the resolution used is given with each application.

The limit Eqn.~\eqref{eq:highn} needs no field line. With $\delta=\varpi_+-\varpi_-$, the factor $X$ cancels,
\begin{equation}\label{eq:shearterm}
  \frac{|B_-^\zeta\Lambda'|}{|\nabla\Theta|}
  =\frac{\big|B_-^\zeta B_+^\zeta\,(\partial_\zeta+\varpi_-\partial_\theta)\,\delta\big|}{|\nabla\theta-\varpi_-\nabla\zeta|}
  \quad\text{where }\delta=0 .
\end{equation}
The curves $\delta=0$ are located on a grid of $256\times192$ points in $\theta$ and $\zeta$ of one field period by
bisection, and $D$ plus Eqn.~\eqref{eq:shearterm} is minimized over them.

\subsection{Differentiable implementation in JAX}\label{sec:jax}
The map from the output of SPEC or SPECTRE to $H$, $M$ and $\lambda$ is a pure function of arrays, which JAX~\cite{JAX} compiles for
central and graphics processing units, vectorizes over elements and regions, and differentiates. For a simple
eigenvalue with $\eta^{\T}M\eta=1$,
\begin{equation}\label{eq:dlambda}
  \dd\lambda=\eta^{\T}(\dd H-\lambda\,\dd M)\,\eta ,
\end{equation}
and reverse-mode differentiation gives the gradient with respect to all equilibrium coefficients in one pass. Along a
family of equilibria the implicit function theorem, applied to the force balance of SPECTRE, supplies the tangent of
the equilibrium. At a crossing of eigenvalues Eqn.~\eqref{eq:dlambda} does not apply. The interface ballooning equation of
section~\ref{sec:balnum} is differentiated in the same way: the integration Eqn.~\eqref{eq:line} of the field line, the
coefficients Eqn.~\eqref{eq:linecoef} and the eigenvalue of Eqn.~\eqref{eq:baldisc} form one differentiable function of the
equilibrium, and
\begin{equation}\label{eq:dlambdam}
  \dd\lambda_m=\ms a^{\dagger}(\dd\ms K-\lambda_m\,\dd\ms N)\,\ms a,\qquad \ms a^{\dagger}\ms N\ms a=1 ,
\end{equation}
where the dagger denotes the conjugate transpose, since $\ms K$ is Hermitian. The time and the memory of a calculation
with the Galerkin operator are given in appendix~\ref{app:cost} for the equilibria examined below.

\section{Verification}\label{sec:verification}
Unless stated otherwise, eigenvalues are given for the area mass Eqn.~\eqref{eq:area}.

\subsection{Convergence and comparison with finite differences}\label{sec:conv}
\begin{figure*}[!tp]
  \centering
  \includegraphics[width=0.9\textwidth]{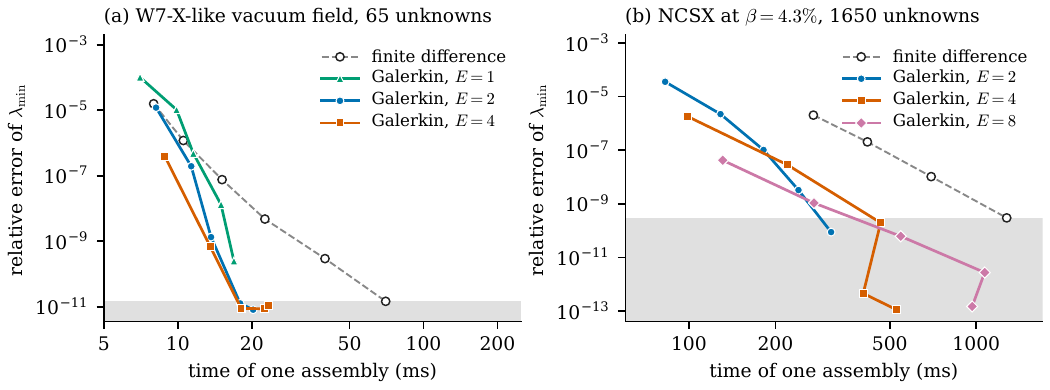}
  \caption{Relative error of the lowest eigenvalue versus the time of one assembly of the Hessian on one GPU
  (NVIDIA A100), for (a) a W7-X-like vacuum field and (b) NCSX at $\beta=4.3\%$. Filled symbols: Galerkin operator with
  $E$ elements per region and the polynomial order $q=4,6,\dots,12$ rising to the right. Open symbols:
  finite-difference operator with (a) 14 to 448 and (b) 14 to 112 radial steps. Grey: below the difference between the two
  most accurate solutions.}
  \label{fig:conv}
\end{figure*}

We examined the Galerkin operator against an independent solution of the same equations. The perturbed Beltrami
equation Eqn.~\eqref{eq:b} forms a linear system for the normal flux and the toroidal field,
\begin{equation}\label{eq:fd}
  \frac{\dd y}{\dd s}=\mathcal A(s)\,y,\qquad y=(Jb^s,\,b_\zeta),
\end{equation}
which is integrated between the interfaces by a fourth-order finite-difference scheme; the force $\jump{\B\cdot\bv}$ is
then evaluated on them. Figure~\ref{fig:conv} shows the error of the lowest eigenvalue for a W7-X-like vacuum field and
for NCSX. The Galerkin error falls exponentially with the polynomial order, and an error of $10^{-9}$ is reached 2.4 times (W7-X-like
field) and 3.8 times (NCSX) faster than with finite differences. The finite-difference operator stores one matrix for every
radial step, so that its memory grows with the number of steps: for NCSX the window of figure~\ref{fig:conv}(b),
$12\le m\le44$ and $5\le n\le32$ ($L=330$), is the largest that fits on the GPU with 112 steps. In the
window Eqn.~\eqref{eq:ncsxwin} of section~\ref{sec:ncsx} only the Galerkin operator runs; with $E=5$ and $q=6$ its error is
$3\e{-9}$ at 6\,s per assembly. For all equilibria of section~\ref{sec:apps} the two Hessians agree
to within $8\e{-7}$ of their norm and have the same number of negative eigenvalues. For NCSX the
derivative Eqn.~\eqref{eq:dlambda} agrees with central differences to within $3\e{-8}$ of its value.

\subsection{Cylinder with ideal and resistive walls}\label{sec:cyl}
Consider a cylinderal plasma with stepped Beltrami fields~\cite{KaiserUecker2004,Hole2006,Hole2007,Hole2009}, for
which Eqn.~\eqref{eq:b} has a closed-form solution~\cite{ChandrasekharKendall1957}. The field within a region is given by,
\begin{equation}\label{eq:cylB}
  B_z=c_1J_0(|\mu|r)+c_2Y_0(|\mu|r),\quad B_\theta=-\frac1\mu\frac{\dd B_z}{\dd r},
\end{equation}
and $B_z=c_1$, $B_\theta=c_2/r$ in the vacuum. The cylinder has two plasma regions, $(\mu,c_1,c_2)=(0.8,1,0)$ for $r<0.7$ and
$(-0.6,1,0.2)$ for $0.7<r<1$, a vacuum with $(c_1,c_2)=(0.95,0.5)$ and an ideal wall at $r=1.6$; the pressures follow
from $\jump{p+\frac12B^2}=0$. For a displacement $\eta\,e^{i(m\theta+kz)}$ the perturbed field of a region is
\begin{gather}
  \bv=\mu\nabla\times(\psi\hat{\mathbf z})+\nabla\times\nabla\times(\psi\hat{\mathbf z}),\quad
  \psi=f(r)\,e^{i(m\theta+kz)}, \nonumber\\
  f''+\frac{f'}{r}+\Big(\mu^2-k^2-\frac{m^2}{r^2}\Big)f=0 ,\label{eq:ck}
\end{gather}
with $f$ a combination of two Bessel functions of order $m$. Condition Eqn.~\eqref{eq:b} on the two faces of the region fixes it,
\begin{equation}\label{eq:cylbc}
  b_r=i\Big(\frac{\mu m}{r}f+kf'\Big)=i\Big(\frac mrB_\theta+kB_z\Big)\eta ,
\end{equation}
with $f$ regular on the axis and $b_r=0$ on the wall, and Eqn.~\eqref{eq:H} is a $2\times2$ matrix on the interfaces,
\begin{equation}\label{eq:cylh}
  h(m,k)\,\eta=\jump{\B\cdot\bv}-\jump{B_\theta^2/r}\,\eta .
\end{equation}
We examined MIST in a cylinder of major radius $R_0$, where the harmonic $(m,n)$ has $k=-n/R_0$.
Inertia is not used: the eigenvalues are those of the area mass Eqn.~\eqref{eq:area}, and the wall mode grows on the time scale
of the wall. For $m=2,3,4$ and
$k=-1.5,-0.5,0.5$ its Hessian per unit area differs from $h$ by the toroidal correction,
\begin{equation}\label{eq:cylerr}
  \max|H-h|=8.5\,R_0^{-2}\,\max|h| ,
\end{equation}
measured at $R_0=10^2$, $10^3$ and $10^4$. The results below are for $R_0=10^4$.

\begin{figure*}[!tp]
  \centering
  \includegraphics[width=0.8\textwidth]{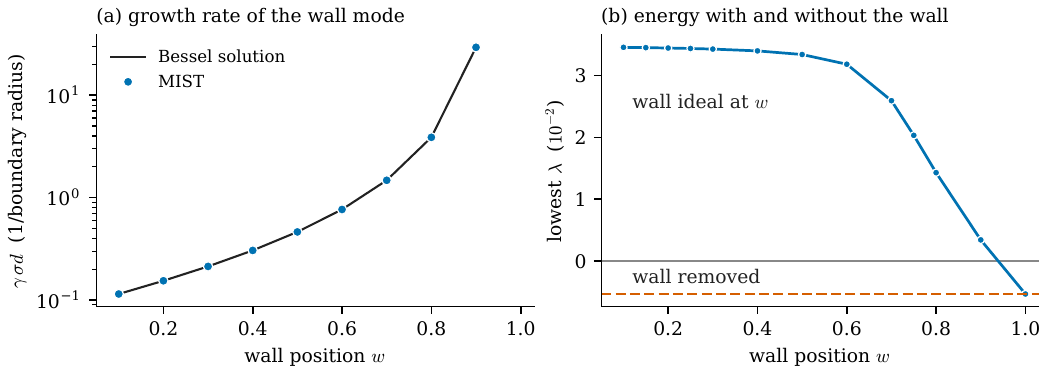}
  \caption{External kink of a cylinder with two plasma regions and a wall at the position $w$ in the vacuum. (a) Growth
  rate of the resistive wall mode: MIST (dots) and the closed-form solution (line). (b) Lowest eigenvalue with an ideal
  wall at $w$ and with the wall removed; a growing wall mode exists where the two differ in sign.}
  \label{fig:cyl}
\end{figure*}

The harmonic $m=2$, $k=-0.5$ is an external kink, $\lambda=-5.4\e{-3}$, which an ideal wall at $r_w=1+0.6\,w$ stabilizes
for $w\le0.9$ (figure~\ref{fig:cyl}). For a resistive wall at $r_w$, Eqn.~\eqref{eq:rwm} reads
\begin{equation}\label{eq:cylrwm}
  \gamma\,\sigma d\;b_r(r_w)=\Big(\frac{m^2}{r_w^2}+k^2\Big)\jump{\phi} ,
\end{equation}
which, with the plasma in balance as in Eqn.~\eqref{eq:rates}, gives one rate for each harmonic. MIST finds one growing mode
at every wall position, as required by Eqn.~\eqref{eq:count}. Its rate rises from $0.11$ at $w=0.1$ to $29$ at $w=0.9$ and
agrees with Eqn.~\eqref{eq:cylrwm} to within $3\e{-7}$ of its value. Thus, MIST is in excellent agreement with the closed-form
solution, in the Hessian and in the growth rate of the wall mode.

\subsection{Interface ballooning equation}\label{sec:balloon}
We examined the equations of section~\ref{sec:short} on cylinders of the kind of section~\ref{sec:cyl}, in which one
interface, at the radius $r=a$, is displaced while its neighbours and the wall are held fixed. 

For each poloidal mode
number $m$ we compute three eigenvalues. The first is exact: the diagonal element of Eqn.~\eqref{eq:cylh} for this
interface, minimized over the axial wavenumber,
\begin{equation}\label{eq:balex}
  \lambda_m^\mathrm{ex}=\min_{k_z}h_{jj}(m,k_z) .
\end{equation}
The second is the local eigenvalue Eqn.~\eqref{eq:symbol} at the same wavevector,
\begin{equation}\label{eq:balloc}
  \lambda_m^\mathrm{loc}=\min_{k_z}\lambda(\kv),\qquad \kv=\frac ma\,\hat{\boldsymbol\theta}+k_z\hat{\mathbf z} .
\end{equation}
The third is $\lambda_m$ of the interface ballooning equation Eqn.~\eqref{eq:balloon}. In a cylinder its coefficients are
constant,
\begin{gather}
  \Theta=\theta-\frac{B_{\theta-}}{aB_{z-}}\,z,\quad |\nabla\Theta|=\frac{|\B_-|}{aB_{z-}},\quad \Gamma_\pm=0, \nonumber\\
  \Lambda=\frac1a\Big(B_{\theta+}-\frac{B_{z+}}{B_{z-}}B_{\theta-}\Big),\quad D=-\frac{\jump{B_\theta^2}}{a} ,\label{eq:balcyl}
\end{gather}
so that $A=e^{i\kappa z}$ and Eqn.~\eqref{eq:rayleigh} becomes
\begin{gather}
  \lambda_m=\min_\kappa\frac1k\Big[\sum_\pm c_\pm(\kv\cdot\B_\pm)^2+\jump{\mu B_t\,\kv\cdot\B}\Big]+D, \nonumber\\
  \kv\cdot\B_-=B_{z-}\kappa,\qquad \kv\cdot\B_+=m\Lambda+B_{z+}\kappa, \label{eq:balconst}
\end{gather}
with $k=m|\nabla\Theta|$. This is Eqn.~\eqref{eq:balloc} for $\kv=m\nabla\Theta+\kappa\hat{\mathbf z}$, except that $k$ keeps
its value at $\kappa=0$. MIST solves Eqn.~\eqref{eq:balloon} on a field line of length $32\pi$ with 1024 points per $2\pi$
and $A=0$ at its ends, and reproduces Eqn.~\eqref{eq:balconst} to within $4\e{-4}$ for $6\le m\le32$.

We take four cylinders with the fields Eqn.~\eqref{eq:cylB} on the inner ($-$) and the outer ($+$) side of the displaced
interface,
\begin{equation}\label{eq:balcases}
  \setlength{\arraycolsep}{3pt}
  \begin{array}{@{}ccccc@{}}
    \text{angle} & a & (\mu,c_1,c_2)_- & (\mu,c_1,c_2)_+ & \Delta_+\\[2pt]
    3.0^\circ & 1 & (0.8,1,0) & (0,0.9,0.45) & 0.4\\
    3.1^\circ & 1 & (0,0.88,0.40) & (0,0.90,0.47) & 0.12\\
    6.7^\circ & 0.88 & (0.8,1,0) & (0,0.88,0.40) & 0.12\\
    17.8^\circ & 1 & (-0.7,1,0) & (-0.7,0.95,0.25) & 2
  \end{array}
\end{equation}
where the angle is that between $\B_-$ and $\B_+$. The inner region contains the axis, $c_-=1$, except in the second
case, where $\Delta_-=0.12$. Since $\Lambda$ is constant and does not vanish, the cylinders belong to regime (i) of
section~\ref{sec:short},
\begin{equation}\label{eq:balslope}
  \lambda_m=m\mathcal V_1+D+\mathcal V_0+O(m^{-1}) ,
\end{equation}
and the interface is stable at high $m$; between $m=48$ and $64$ the slope of MIST is $\mathcal V_1$ to within $1.3\%$.

\begin{figure*}[!tp]
  \centering
  \includegraphics[width=0.9\textwidth]{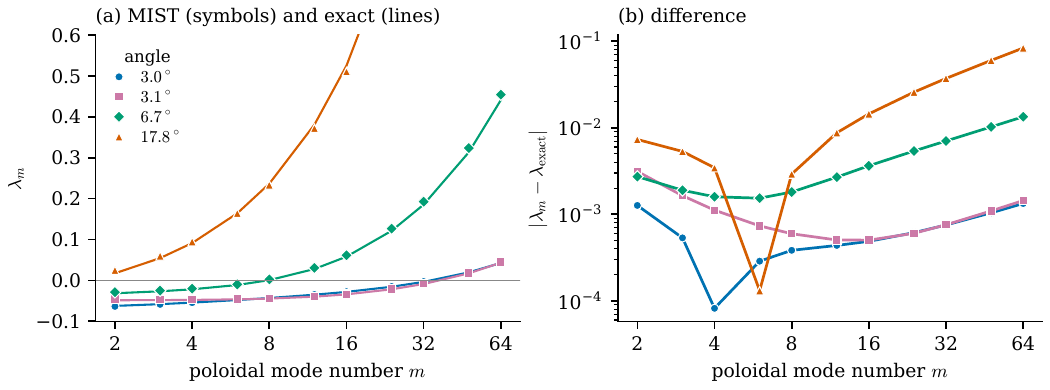}
  \caption{Interface ballooning equation for the four cylinders Eqn.~\eqref{eq:balcases}, labelled by the angle between the
  fields on the two sides of the displaced interface. (a) Lowest eigenvalue versus the poloidal mode number: $\lambda_m$
  of Eqn.~\eqref{eq:balloon} from MIST (symbols) and the exact $\lambda_m^\mathrm{ex}$ of Eqn.~\eqref{eq:balex} (lines). (b) Magnitude
  of the difference.}
  \label{fig:balloon}
\end{figure*}

In Figure~\ref{fig:balloon}, we compared $\lambda_m$ with $\lambda_m^\mathrm{ex}$. The ballooning equation reproduces the
unstable eigenvalues at low $m$ and the mode number at which the interface becomes stable. The difference is at most
$3.1\e{-3}$ at $3^\circ$ and grows with the angle and with $m$, to $8.3\e{-2}$, i.e.\ $3.7\%$ of $\lambda_m$, at
$17.8^\circ$ and $m=64$. The reason is that $k$ is held at $m|\nabla\Theta|$ in Eqn.~\eqref{eq:balconst}, which changes the
slope in $m$ by $1.3\%$ at $3^\circ$, $2.5\%$ at $6.7^\circ$ and $4\%$ at $17.8^\circ$. The local
eigenvalue Eqn.~\eqref{eq:balloc} does not use this approximation: $|\lambda_m^\mathrm{loc}-\lambda_m^\mathrm{ex}|\le4\e{-4}$
for $m\ge16$ in all four cases. 
\par
Later in this article, we set the angle is at most $1.9^\circ$ for NCSX at $\beta=4.3\%$ and $0.9^\circ$ for QAS3 at $\beta=2.7\%$. 

\subsection{Comparison with TERPSICHORE}\label{sec:terps}
We compared MIST with the ideal MHD code TERPSICHORE~\cite{Anderson1990} on QAS3, a quasi-axisymmetric stellarator with
$N_\mathrm{fp}=3$ that was proposed by Garabedian~\cite{Garabedian2000,Garabedian2002}. We take the boundary and the pressure
profile from a benchmark case of TERPSICHORE, a variant with a larger aspect ratio, whose major radius is $5.33$\,m and minor
radius $0.89$\,m. The smooth equilibria are solved with DESC~\cite{DESC}; the plasma carries a net toroidal current of about
$75$\,kA, and its pressure is raised in proportion to $\beta=2.6$, $4.0$, $5.4$ and $8.2\%$. The SPECTRE equilibria have
12 regions of equal toroidal flux. Both codes use the same Boozer harmonics $\sin(m\theta_B-n\phi_B)$~\cite{Boozer1981}, with
$m\le20$, $|n|\le10$ for $\nu=1$ and $m\le26$, $|n|\le15$ for $\nu=0$, and the same conducting wall at twice the minor radius. The
TERPSICHORE results are for 256 radial intervals; modes that alternate between neighbouring radial nodes are discarded.

The kinetic energies of the two codes differ, so that we compare the signs of the eigenvalues and the shapes of the modes. For the
displacement $u$ of a TERPSICHORE mode, taken on the interfaces, and the unstable modes $\eta_k$ of MIST with
$\eta_k^{\T}M\eta_k=1$, the overlap is
\begin{equation}\label{eq:overlap}
  \mathcal O=\sum_{\lambda_k<0}\frac{(\eta_k^{\T}Mu)^2}{u^{\T}Mu}\le1 .
\end{equation}

\begin{table}[!tp]
  \centering\small
  \caption{Number of unstable modes of QAS3 in MIST and in TERPSICHORE (T), and the overlap Eqn.~\eqref{eq:overlap} of the lowest mode of
  TERPSICHORE with the unstable modes of MIST. At $\beta=2.6\%$ the numbers of MIST change by at most one with the Fourier window.}
  \label{tab:terps}
  \setlength{\tabcolsep}{3pt}
  \begin{tabular}{@{}llccccccccc@{}}
    \toprule
    & & \multicolumn{3}{c}{$\beta=2.6\%$} & \multicolumn{3}{c}{$\beta=4.0\%$} & \multicolumn{3}{c}{$\beta=5.4\%$}\\
    \cmidrule(lr){3-5}\cmidrule(lr){6-8}\cmidrule(l){9-11}
    $\nu$ & boundary & MIST & T & $\mathcal O$ & MIST & T & $\mathcal O$ & MIST & T & $\mathcal O$\\
    \midrule
    1 & fixed & 0 & 0 & -- & 0 & 0 & -- & 1 & 0 & --\\
    1 & free  & 3 & 2 & 0.99 & 5 & 3 & 0.99 & 7 & 4 & 0.98\\
    0 & fixed & 0 & 0 & -- & 2 & 0 & -- & 4 & 2 & 0.89\\
    0 & free  & 2 & 0 & -- & 5 & 1 & 0.91 & 7 & 4 & 0.92\\
    \bottomrule
  \end{tabular}
\end{table}

\begin{figure*}[!tp]
  \centering
  \includegraphics[width=1\textwidth]{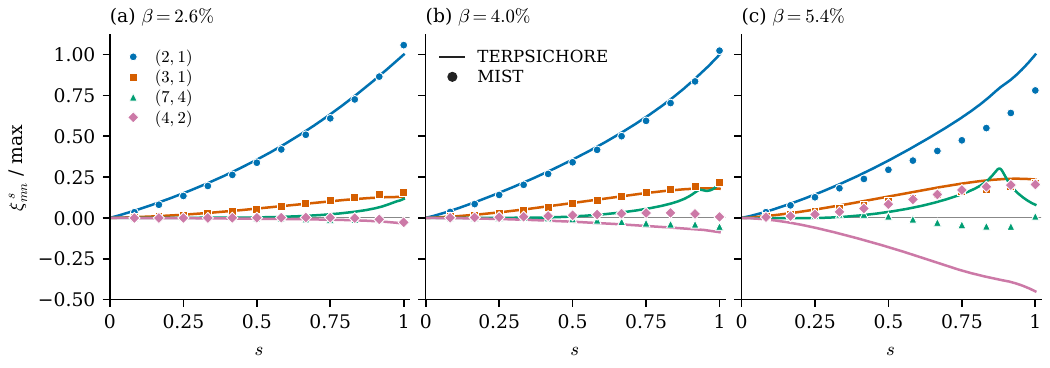}
  \caption{External kink of QAS3 for $\nu=1$ with the free boundary: Boozer harmonics $(m,n)$ of the radial displacement $\xi^s$ of the
  lowest mode of TERPSICHORE (lines) and of the MIST mode with the largest overlap (symbols, on the interfaces). This single
  mode has an overlap of (a) $0.99$, (b) $0.93$ and (c) $0.31$.}
  \label{fig:terps}
\end{figure*}

Table~\ref{tab:terps} and figure~\ref{fig:terps} show the result. For $\nu=1$ both codes find QAS3 stable with the fixed boundary
at $\beta=2.6$ and $4.0\%$ and unstable with the free boundary. The lowest mode is an external kink led by the harmonic $(2,1)$, and
its radial structure agrees at $\beta=2.6$ and $4.0\%$. At $\beta=5.4\%$ MIST has several unstable modes with close eigenvalues, which
share the kink: no single one reproduces it, but together they contain $98\%$ of it.

MIST finds at least as many unstable modes as TERPSICHORE in every case of table~\ref{tab:terps}. This is expected, since the relaxed regions admit perturbations that
reconnect the field, which ideal MHD forbids, and since the pressure gradient is concentrated on the interfaces. At $\beta=8.2\%$ the
eigenvalues of TERPSICHORE do not converge when the smoothing of its resonant currents is reduced, because the surface $\iota=3/5$ lies in the
steep pressure gradient. The modes of the two codes with the fixed boundary have little in common there, and no conclusion is drawn from
this case.

\section{Applications}\label{sec:apps}

\subsection{Free-boundary equilibria with a wall}\label{sec:tok}
\begin{figure*}[!tp]
  \centering
  \includegraphics[width=1\textwidth]{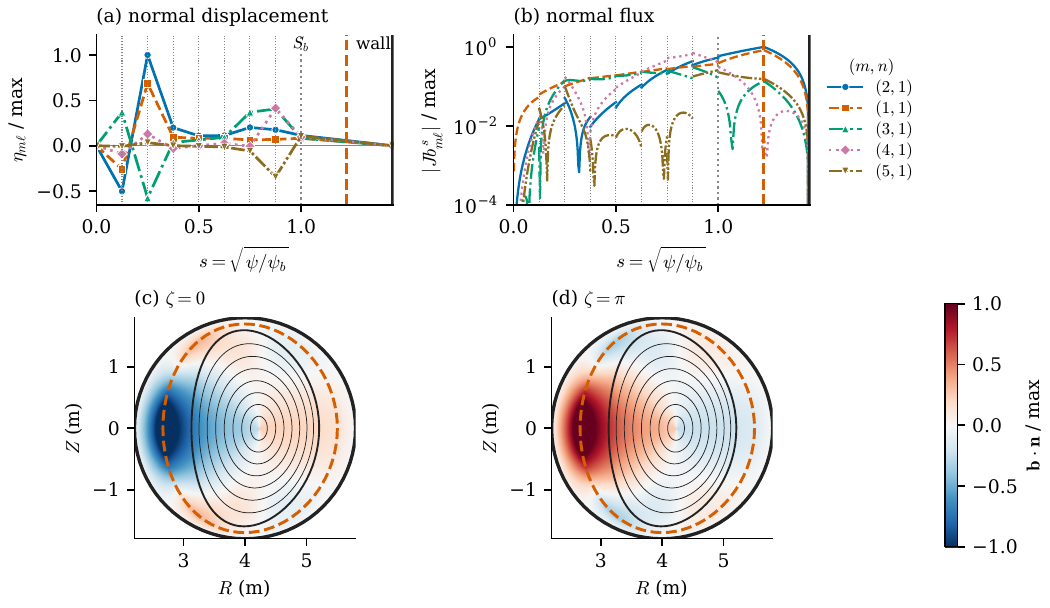}
  \caption{Slowest decaying $n=1$ wall mode of the free-boundary tokamak with a resistive wall at $w=0.5$ (orange, dashed).
  (a) Five leading harmonics of the normal displacement on the interfaces versus $s=\sqrt{\psi/\psi_b}$, where $\psi$ is the
  toroidal flux inside an interface and $\psi_b$ that inside the plasma boundary $S_b$, so that $s=1$ on $S_b$ and $s>1$ in the vacuum;
  the resistive wall is at $s=1.22$ and the conducting wall at $s=1.45$. (b) Perturbed normal
  flux of these harmonics versus $s$, which is interpolated linearly in the radial coordinate of each region between its faces
  (dotted: interfaces; black: conducting wall). The flux jumps at an interface
  because the two sides carry different equilibrium fields, $\jump{\bv\cdot\nv}=\nabla_s\cdot(\eta\jump{\B})$. (c), (d) Perturbed
  normal field $\bv\cdot\nv$ in two toroidal planes.}
  \label{fig:rwmtok}
\end{figure*}

We examined a free-boundary tokamak with eight plasma regions, computed by SPECTRE. The interface $S_j$ encloses the
toroidal flux $\psi_j$, and the stepped pressure is linear in the flux,
\begin{equation}\label{eq:tokprof}
  \psi_j=\Big(\frac j8\Big)^2\psi_b,\qquad p_i=\hat p\,\Big(1-\frac{\psi_i+\psi_{i+1}}{2\psi_b}\Big),
\end{equation}
for $j=1,\dots,8$ and $i=0,\dots,7$, with $\psi_0=0$ and $\psi_b$ the flux in the plasma. The toroidal current $I_j$
inside $S_j$ is prescribed, without current sheets on the interfaces,
\begin{equation}\label{eq:tokcur}
  I_j/I_8=0.03,\ 0.13,\ 0.28,\ 0.46,\ 0.66,\ 0.84,\ 0.97,\ 1 .
\end{equation}
The plasma boundary of the equilibrium is D-shaped,
\begin{gather}
  R=4.07+1.04\cos\theta+0.09\cos2\theta, \nonumber\\
  Z=1.60\sin\theta \label{eq:tokbdy}
\end{gather}
in metres, and the computational boundary is a circle of radius $1.8$\,m around $R=4.0$\,m. From the innermost interface
to the plasma boundary the rotational transform falls from $|\iota|=0.50$ to $0.19$, and the local $\beta=2p/\langle B^2\rangle$
from $1.5\%$ to $0.16\%$. Two $n=1$ modes are unstable with a distant wall. The lower one, $\lambda=-2.1\e{-6}$, is an external mode of
the outermost interfaces that is led by $m=3$ and 4 and is stabilized by an ideal wall at $w\approx0.2$. The other,
$\lambda=-8.9\e{-7}$, is an $m=2$ mode of the innermost interface that does not feel the wall. The eigenvalues rise
as the wall approaches, and the number of growing wall modes obeys Eqn.~\eqref{eq:count}. With a resistive wall half-way to the edge of the computational
domain, $w=0.5$, the same two modes are unstable with the wall ideal and with the wall removed. The wall, therefore, adds no growing
mode, and all modes that are tied to it decay; figure~\ref{fig:rwmtok} shows how the slowest one, with
$\gamma\,\sigma d=-4.3$\,m$^{-1}$, passes through the wall.

\begin{figure*}[!tp]
  \centering
  \includegraphics[width=1\textwidth]{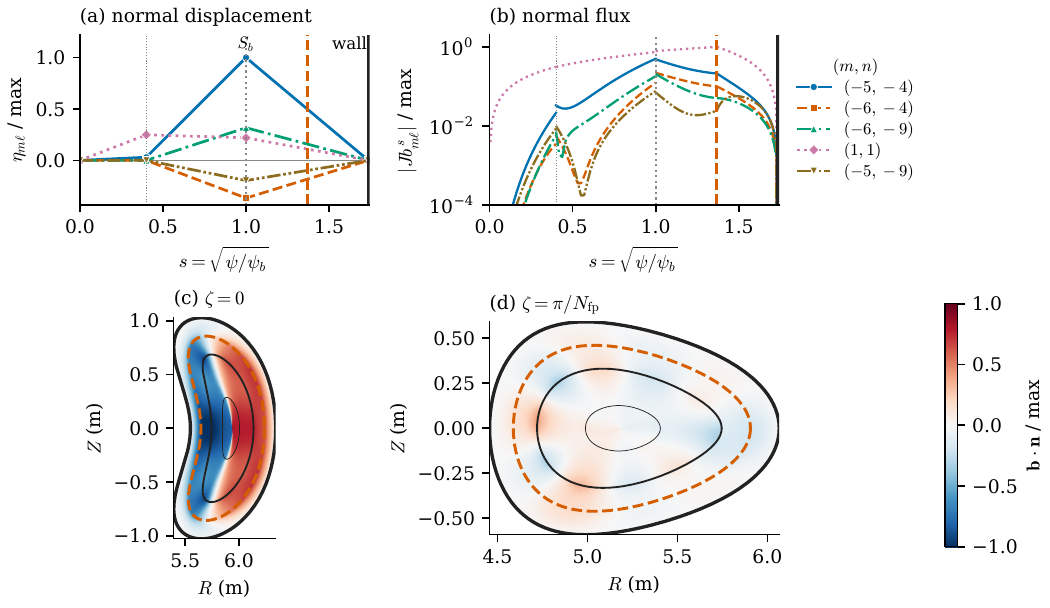}
  \caption{Slowest decaying wall mode of the W7-X-like vacuum field with a resistive wall at $w=0.5$, displayed as in
  figure~\ref{fig:rwmtok}, for the family $\nu=1$ and $N_\mathrm{fp}=5$. The resistive wall is at $s=1.37$ and the
  conducting wall at $s=1.74$.}
  \label{fig:rwmw7x}
\end{figure*}

We also examined a vacuum field, which minimizes the magnetic energy at given fluxes and must be stable. For a
W7-X-like vacuum field with $N_\mathrm{fp}=5$ all eigenvalues are positive except one, $-2.2\e{-5}$. An equilibrium code
leaves a force residual $f_j=\jump{p+\frac12B^2}$ on $S_j$, which changes an eigenvalue by up to about
\begin{equation}\label{eq:floor}
  \lambda_f=\frac{\sum_j\int_{S_j}|f_j\,\nabla\cdot\nv|\,\eta^2\,\dd S}{\sum_j\int_{S_j}\eta^2\,\dd S} .
\end{equation}
The sign of an eigenvalue with $|\lambda|<\lambda_f$ carries no meaning. For the W7-X-like field $\lambda_f=2.9\e{-4}$, so that the
negative eigenvalue is consistent with a stable vacuum field. For the two unstable modes of the tokamak $\lambda_f=1.6\e{-5}$ and
$3.7\e{-5}$ exceed $|\lambda|$ as well; that case, therefore, shows the effect of the wall rather than stability itself.
With a resistive wall at $w=0.5$ all wall modes of the W7-X-like field decay as well; the slowest one, with
$\gamma\,\sigma d=-9.6$\,m$^{-1}$, is shown in figure~\ref{fig:rwmw7x}.

\subsection{Finite Pressure scan of NCSX geometry}\label{sec:ncsx}
NCSX~\cite{Zarnstorff2001} is a quasi-axisymmetric stellarator with $N_\mathrm{fp}=3$. The equilibria have a fixed
boundary and six regions of equal toroidal flux. The stepped pressure is scaled by a factor $p_s$,
\begin{equation}\label{eq:ncsxprof}
  \psi_j=\frac j6\,\psi_b,\qquad p_i=p_s\,\hat p_i ,
\end{equation}
with $\hat p_i/\hat p_0=1$, $0.92$, $0.76$, $0.54$, $0.26$ and $0.04$ from the axis outwards and $p_s=0$ to $1.1$. The
toroidal current $I_j$ inside $S_j$ is prescribed and is the same at every $p_s$,
\begin{equation}\label{eq:ncsxcur}
  I_j/I_b=0.05,\ 0.16,\ 0.33,\ 0.58,\ 0.87
\end{equation}
for $j=1,\dots,5$, where $I_b=177$\,kA is the current inside the boundary. The equilibrium at zero pressure is, therefore, not
a vacuum field. Since the current density of a region is $\mu_i\B$, the volume average of the parallel current density is
\begin{equation}\label{eq:jpar}
  \langle j_\parallel\rangle=\frac1V\sum_i\mu_i\int_{V_i}|\B|\,\dd V ,
\end{equation}
without the current sheets of the interfaces. The volume-averaged $\beta=2\int p\,\dd V/\int B^2\,\dd V$ rises from $0$
to $4.7\%$ in the scan and is $4.3\%$ at $p_s=1$. The rotational transform rises
from $|\iota|=0.46$ on $S_1$ to $0.68$ on $S_5$ at $\beta=4.3\%$, and from $0.45$ to $0.67$ at $\beta=0$.

\begin{figure*}[!tp]
  \centering
  \includegraphics[width=1\textwidth]{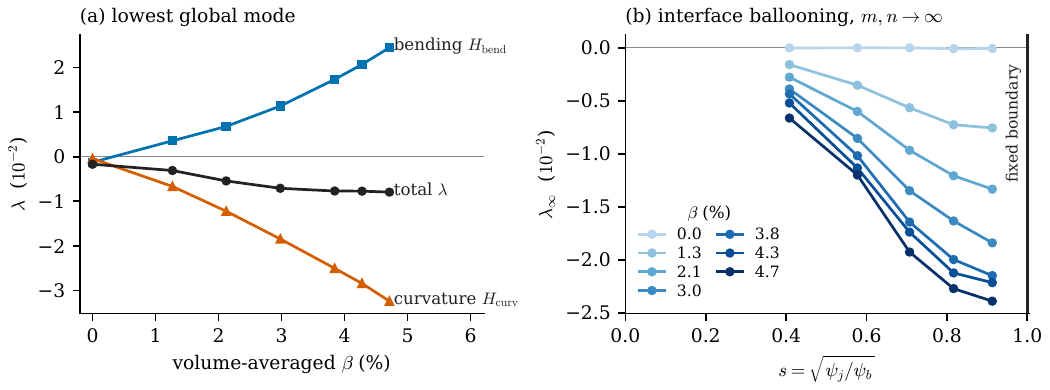}
  \caption{Pressure scan of NCSX; negative values are unstable. (a) Lowest eigenvalue of the global operator in the
  window Eqn.~\eqref{eq:ncsxwin} and its bending and curvature parts, versus the volume-averaged $\beta$. (b) Limit $m\to\infty$, $n\to\infty$ of the
  interface ballooning equation, $\lambda_\infty$ of Eqn.~\eqref{eq:highn}, on the five interfaces versus
  $s=\sqrt{\psi_j/\psi_b}$, for the seven values of $\beta$. The boundary at $s=1$ is fixed and is not displaced.}
  \label{fig:ncsx}
\end{figure*}

We compute the family $\nu=1$ with the area mass Eqn.~\eqref{eq:area}, i.e.\ without inertia, in the Fourier window
\begin{equation}\label{eq:ncsxwin}
  -12\le m\le56,\qquad -22\le n\le53,\qquad L=1794,
\end{equation}
and split the lowest eigenvalue into the parts of $H_\mathrm{bend}$ and $H_\mathrm{curv}$ (section~\ref{sec:eig}),
\begin{equation}\label{eq:split}
  \lambda=\underbrace{\eta^\T H_\mathrm{bend}\,\eta}_{\lambda_\mathrm{bend}}
         +\underbrace{\eta^\T H_\mathrm{curv}\,\eta}_{\lambda_\mathrm{curv}},\qquad \eta^\T M\eta=1 .
\end{equation}
With $\langle j_\parallel\rangle$ in MA\,m$^{-2}$,  below we showed the eigenvalues (in units of $10^{-3}$) and $n_-$
the number of negative eigenvalues, the scan gives (figure~\ref{fig:ncsx}(a))
\begin{equation}\label{eq:ncsxscan}
  \setlength{\arraycolsep}{3.5pt}
  \begin{array}{@{}ccccccc@{}}
    p_s & \langle j_\parallel\rangle & \beta & \lambda & \lambda_\mathrm{bend} & \lambda_\mathrm{curv} & n_-\\[2pt]
    0 & 0.547 & 0 & -1.7 & -1.2 & -0.4 & 23\\
    0.3 & 0.547 & 1.3 & -3.1 & 3.6 & -6.7 & 13\\
    0.5 & 0.546 & 2.1 & -5.4 & 6.8 & -12.2 & 15\\
    0.7 & 0.546 & 3.0 & -7.1 & 11.4 & -18.4 & 15\\
    0.9 & 0.546 & 3.8 & -7.7 & 17.3 & -25.0 & 15\\
    1 & 0.546 & 4.3 & -7.7 & 20.7 & -28.4 & 15\\
    1.1 & 0.546 & 4.7 & -7.9 & 24.4 & -32.4 & 17
  \end{array}
\end{equation}
The force residual Eqn.~\eqref{eq:floor} gives $\lambda_f=0.2$ to $0.8\e{-3}$, which is below $|\lambda|$ at every pressure.

\begin{figure*}[!tp]
  \centering
  \includegraphics[width=0.9\textwidth]{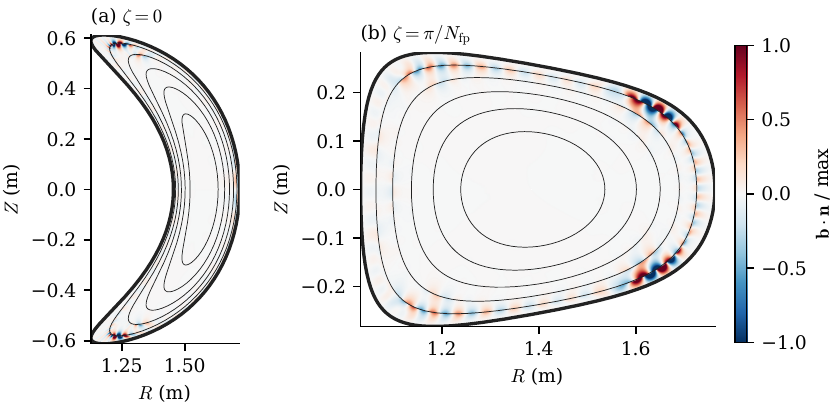}
  \caption{Most unstable mode of NCSX at the volume-averaged $\beta=4.3\%$, computed with $0\le m\le44$: perturbed
  normal field $\bv\cdot\nv$ at the toroidal angles (a) $\zeta=0$ and (b) $\zeta=\pi/N_\mathrm{fp}$. Lines: interfaces; thick line:
  fixed boundary.}
  \label{fig:ncsxmode}
\end{figure*}

For every $\beta>0$ the most unstable mode is localized on the outermost interface $S_5$: this interface holds more
than $96\%$ of $\sum_j\int_{S_j}\eta^2\,\dd S$, and the other four interfaces hardly move (figure~\ref{fig:ncsxmode}).
The displacement has a short poloidal wavelength. Its largest Fourier harmonics have $m=27$ to $41$ and $n=11$ to $26$,
and none of them holds more than $3\%$ of the mode. The bending part of the eigenvalue is positive and the curvature
part outweighs it, i.e.\ the mode is driven by the pressure step through $D=-2\jump{p}\kappa_n$. The eigenvalue falls
slowly as the window widens, because harmonics of shorter wavelength enter: with $m\le44$, $56$ and $68$ it is $-7.6$,
$-7.7$ and $-7.8\e{-3}$ at $\beta=4.3\%$, and $-2.6$, $-3.1$ and $-3.5\e{-3}$ at $\beta=1.3\%$.

At $\beta=0$ the bending part is negative: the instability is driven by the current and not by the pressure. The lowest
mode is led by $(m,n)=(3,2)$ on $S_5$, where $|\iota|=0.67$ lies next to $2/3$, and its eigenvalue is the same to five
digits with $m\le56$ and $68$. The other unstable modes at $\beta=0$ are likewise close to the resonance of their
interface, e.g.\ $(2,1)$ on $S_2$ and $(9,5)$ on $S_3$. The $(3,2)$ mode remains unstable in the whole scan, with
$\lambda=-1.0$ to $-2.3\e{-3}$.

The interface ballooning equation Eqn.~\eqref{eq:balloon} is solved on field lines of 20 field periods that start at
$\theta=0$, $\pi/2$, $\pi$ and $3\pi/2$, with 768 points per period; at $m=2048$ at least 384 points per period are
required. On $S_5$ at $m=32$, the
mode number of the global mode, its lowest value $\lambda_{32}$ follows the global eigenvalue,
\begin{equation}\label{eq:ncsxbal}
  \lambda_{32}/\lambda=0.92,\ 0.91,\ 0.90,\ 0.88,\ 0.86,\ 0.84
\end{equation}
for $\beta=1.3$ to $4.7\%$, although the neighbouring interfaces are held fixed and only four field lines are used. The
outer neighbour of $S_5$ is the fixed boundary, in the ballooning equation and in the global operator alike. Beyond
the window $\lambda_m$ falls further. The misalignment $\Lambda$ changes sign on every interface, so that $\lambda_m$
does not rise with $m$ but approaches the limit $\lambda_\infty$ of Eqn.~\eqref{eq:highn}, regime (iii) of
section~\ref{sec:short}, which figure~\ref{fig:ncsx}(b) shows. For every $\beta>0$ the limit is negative on all five
interfaces; it falls with $\beta$ and from the innermost to the outermost interface, where
$\lambda_\infty=-2.2\e{-2}$ at $\beta=4.3\%$. At $\beta=0$ it vanishes to within the force residual,
$|\lambda_\infty|\le1.0\e{-4}$, because $D=-2\jump{p}\kappa_n$ is zero where the fields are parallel. On the four field
lines $\lambda_m$ has reached $38$ to $85\%$ of the limit at $m=2048$. At $\beta=4.3\%$, on the field lines through
the points that minimize Eqn.~\eqref{eq:highn}, it reaches about $80\%$ of the limit at $m=2048$ and agrees with it to within
$0.1\%$ at $m=2^{20}$.

By Eqn.~\eqref{eq:highn}, an interface is unstable at short wavelength where
\begin{equation}\label{eq:jumpcrit}
  2\jump{p}\,\kappa_n>\frac{|B_-^\zeta\Lambda'|}{|\nabla\Theta|}\quad\text{at a zero of }\Lambda ,
\end{equation}
i.e.\ where the pressure jump in unfavourable curvature exceeds the shear of the field across the interface. Ideal MHD
compares the pressure gradient with the shear of a smooth profile instead. It is recovered from MRxMHD for $N\to\infty$
at a fixed wavelength, $k\Delta_\pm\to0$~\cite{Dennis2013}, which is the opposite of the ordering $k\Delta_\pm\gg1$
of Eqn.~\eqref{eq:balloon} (section~\ref{sec:short}). Here $N=5$ and $k\Delta_\pm\approx3$ for the mode on $S_5$, so that the
entire pressure gradient acts as five steps, each of which is unstable by itself. The scan is, therefore, not expected to decide the $\beta$ limit of NCSX; that requires enough regions for $k\Delta_\pm<1$ at the wavelengths of interest.

\subsection{Growth rates with inertia}\label{sec:rates}
Here, we examined the mass models in the ideal limit, in which a smooth cylinder is cut into $N+1$ regions. The cylinder is
force-free, without pressure and with an ideal wall at $r=1$,
\begin{gather}
  \nabla\times\B=\bar\mu(r)\,\B,\qquad \bar\mu=\hat\mu\,(1-r^2), \nonumber\\
  \frac1r\frac{\dd(rB_\theta)}{\dd r}=\bar\mu B_z,\quad \frac{\dd B_z}{\dd r}=-\bar\mu B_\theta,\quad B_z(0)=1 .\label{eq:ffcyl}
\end{gather}
The regions have equal width, each has the mean of $\bar\mu$, and the field is continuous on the interfaces,
\begin{equation}\label{eq:stepped}
  r_j=\frac{j}{N+1},\quad \mu_i=(N+1)\!\int_{r_i}^{r_{i+1}}\!\bar\mu\,\dd r,\quad \jump{\B}=0 ,
\end{equation}
so that the interfaces carry neither a current sheet nor a pressure jump. We take two $m=1$ kinks $e^{i(m\theta+kz)}$:
$(\hat\mu,k)=(3,-1.4)$, which has no resonant surface, and $(2,-0.8)$, an internal kink with $mB_\theta/r+kB_z=0$ at
$r=0.85$. With unit density and time in units of the Alfv\'en time $1/B_z(0)$, the growth rates of ideal
MHD~\cite{Freidberg2014} and the limits $N\to\infty$ of the two masses are
\begin{equation}\label{eq:ffrates}
  \begin{array}{@{}lccc@{}}
    (\hat\mu,k) & \text{ideal MHD} & E\times B & \text{incompr.}\\[2pt]
    (3,-1.4) & 0.1597 & 0.1588 & 0.1783\\
    (2,-0.8) & 0.0835 & 0.0834 & 0.0882
  \end{array}
\end{equation}
With ${\bf E}\times {\bf B}$ mass Eqn.~\eqref{eq:exb}, growth rates converge at second order in $1/N$ to within $0.6\%$ of the
ideal MHD values. The incompressible mass Eqn.~\eqref{eq:flow} remains $6$ to $12\%$ above them, since its flow is not tied
to the field and carries less kinetic energy.

For the internal and the external mode of the tokamak of section~\ref{sec:tok} both models give
$\gamma\tau_A\approx0.05$ and $0.03$ at uniform density. The isothermal density follows the pressure Eqn.~\eqref{eq:tokprof},
\begin{equation}\label{eq:tokrho}
  \frac{\rho_i}{\rho_0}=\frac{p_i}{p_0}=1,\ 0.97,\ 0.91,\ 0.81,\ 0.69,\ 0.53,\ 0.34,\ 0.12 ,
\end{equation}
and raises the growth rate of the external mode by a factor of 2.3 and that of the internal mode by about $1\%$.

\section{Tearing-mode predictions in QAS3}\label{sec:qas3}
\begin{figure*}[!tp]
  \centering
  \includegraphics[width=\textwidth]{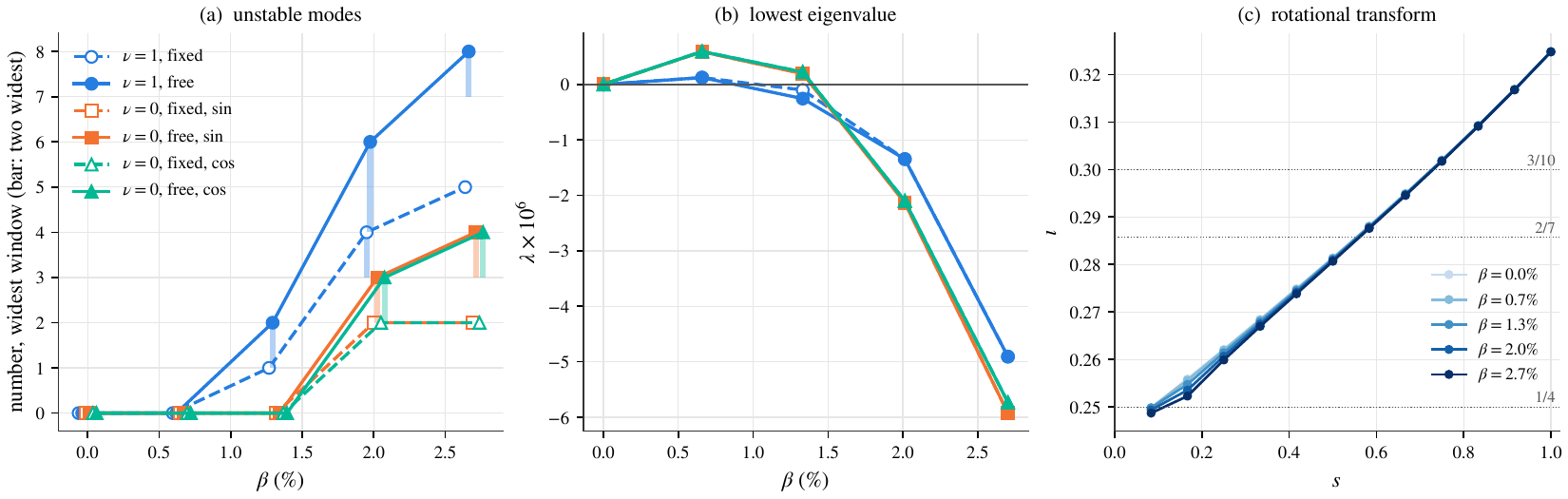}
  \caption{QAS3 from $\beta=0$ at zero net toroidal current, for the family $\nu=1$ and the two parities of $\nu=0$ with the
  fixed (open symbols) and the free plasma boundary (filled symbols). (a) Number of unstable modes; the bars extend to
  the number in a smaller Fourier window. (b) Lowest eigenvalue. (c) Rotational transform on the interfaces; dotted:
  rational values.}
  \label{fig:qas3beta}
\end{figure*}

In this section, we make predictions for the QAS3 equilibrium (a variant of the configuration of
Garabedian~\cite{Garabedian2000,Garabedian2002}), starting from $\beta=0$ with zero net toroidal current
and raising the pressure to $\beta=2.7\%$ at fixed helicity and fluxes of every region. The boundary and the pressure profile are those of
section~\ref{sec:terps}, and the SPECTRE equilibria again have 12 regions of equal toroidal flux. The state at $\beta=0$ is the vacuum field in the QAS3 boundary. Its helicities
and fluxes are held while the stepped pressure is raised to
\begin{equation*}
  \beta=\frac{2\int p\,\dd V}{\int B^2\,\dd V}=0,\ 0.66,\ 1.33,\ 2.01\ \text{and}\ 2.70\% .
\end{equation*}
The net toroidal current stays below $7$\,kA, and the rotational transform on the interfaces between $0.249$ and $0.325$
(figure~\ref{fig:qas3beta}(c)): $\iota=1/4$ lies close to the innermost interface and $\iota=1/3$ just outside the
plasma. With the free boundary the plasma is surrounded by a
vacuum and a conducting wall at twice its minor radius. We examine both parities of $\nu=0$, with $\gamma_a=5/3$, and
$\nu=1$, which is equivalent to $\nu=2$. The Hessian of the cosines Eqn.~\eqref{eq:cosine} agrees with the closed form of a
cylinder to within $10^{-6}$ and with SPECTRE for displaced interfaces of QAS3 to within $4\e{-4}$. At $\beta=0$ the lowest eigenvalues are zero to within
$2\e{-9}$, consistent with a stable vacuum field; eigenvalues above $-10^{-8}$ are regarded as marginal.

\begin{figure*}[!tp]
  \centering
  \includegraphics[width=\textwidth]{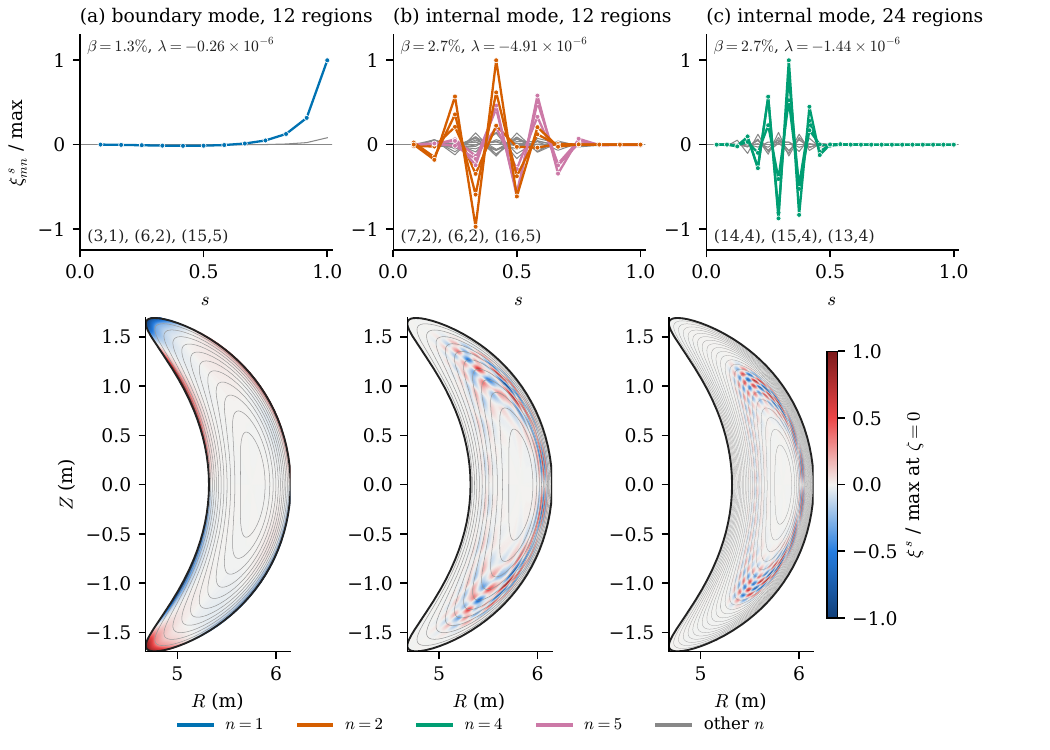}
  \caption{Unstable modes of QAS3 for $\nu=1$ with the free boundary: (a) the mode of the plasma boundary at
  $\beta=1.3\%$, and the lowest internal mode at $\beta=2.7\%$ with (b) 12 and (c) 24 regions. Top: Boozer harmonics of
  the radial displacement $\xi^s=\eta\,|\nabla s|$ on the interfaces (dots); the three leading harmonics $(m,n)$ are
  given in the lower left. Bottom: $\xi^s$ at $\zeta=0$; thin lines: interfaces, thick line: plasma boundary.}
  \label{fig:qas3modes}
\end{figure*}

\emph{Onset.} All modes are stable at $\beta=0.66\%$ (figure~\ref{fig:qas3beta}). The first to become unstable, at
$\beta\approx0.9\%$, is a mode of the plasma boundary that is led by the harmonic $(3,1)$
(figure~\ref{fig:qas3modes}(a)). It is absent when the boundary is fixed, and its resonance $\iota=1/3$ lies just outside
the plasma: it is the counterpart of an external kink. The onset is interpolated between the eigenvalues
$2.6\e{-7}$ at $\beta=0.66\%$ and $-3.5\e{-7}$ at $1.33\%$, in the window $|m|\le38$, $|\ell|\le9$. It requires a wide Fourier window: at
$\beta=1.33\%$ the eigenvalue is $2.1\e{-7}$, $-2.6\e{-7}$ and $-3.5\e{-7}$ for $|\ell|\le5$, $7$ and $9$, whereas a wider window in $m$
changes it by $2\%$. The force residual does not
affect this result: $\lambda_f=7\e{-9}$ for this mode. A $(4,1)$ mode of the innermost interface, close to its
resonance $\iota=1/4$, does not require the free boundary. Its eigenvalue of $-1.0\e{-7}$ at $\beta=1.33\%$ is comparable
with $\lambda_f=0.8\e{-7}$, and it is clearly unstable at $\beta=2.0\%$, where $\lambda=-8.4\e{-7}$ and $\lambda_f=1.1\e{-7}$.
Both parities of the family $\nu=0$ become unstable
between $\beta=1.33$ and $2.0\%$.

At $\beta=2.7\%$ eight modes of the family $\nu=1$ and four of each parity of the family $\nu=0$ are unstable with
the free boundary. The lowest ones are internal, with $\lambda=-4.9\e{-6}$ for $\nu=1$, led by $(7,2)$, and
$\lambda=-5.9\e{-6}$ (sine) and $-5.7\e{-6}$ (cosine) for $\nu=0$, both led by $(10,3)$. The two parities have the same number of unstable modes at
every $\beta$, since the phase of a mode with such a high mode number hardly affects its energy; the new terms in Eqn.~\eqref{eq:cosine} raise the
lowest eigenvalue by only $2\%$. The displacement of the internal modes changes sign from one interface to the next
(figure~\ref{fig:qas3modes}(b)), so that their radial scale is the width of a region. When the number of regions is doubled
to 24, the mode of the plasma boundary keeps its shape, whereas the lowest internal modes move to higher mode numbers
(figure~\ref{fig:qas3modes}(c)): they are not converged in the number of regions. They are not ballooning modes of a
single interface either, since Eqn.~\eqref{eq:balloon}, solved for $m=8$ to $128$, gives positive eigenvalues on the interfaces where the
lowest internal mode resides; in this range only the interfaces next to the plasma boundary are unstable to ballooning, for
$m\ge64$.

\begin{figure*}[!tp]
  \centering
  \includegraphics[width=\textwidth]{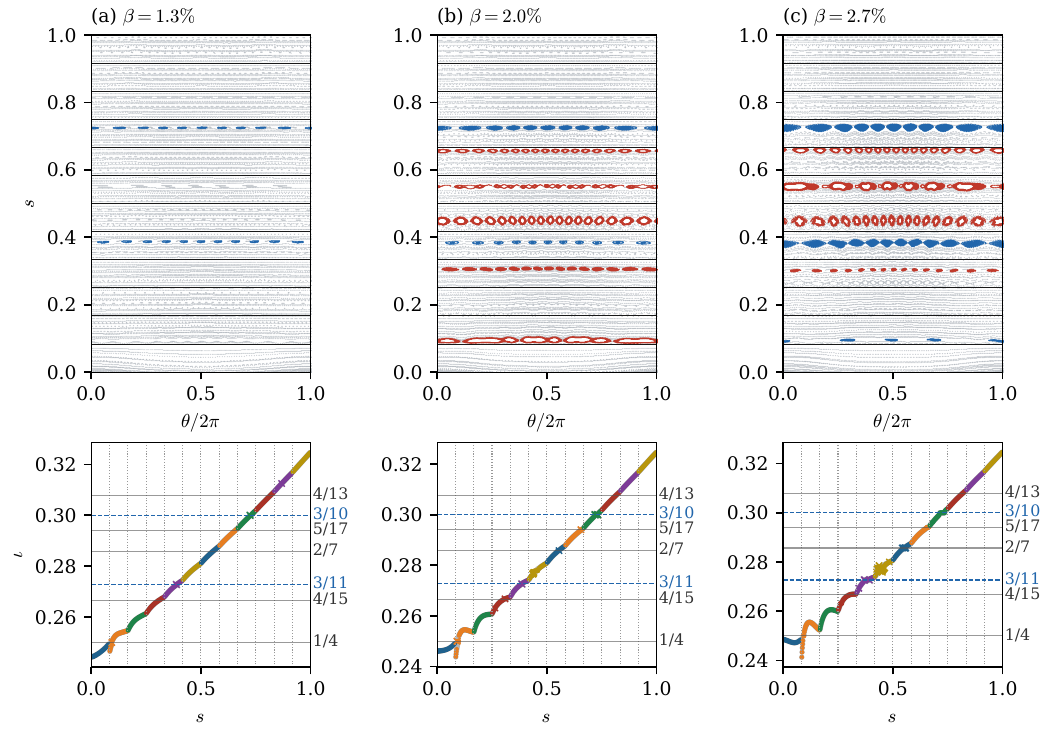}
  \caption{Field lines of QAS3 perturbed by the lowest mode for $\nu=1$ with the free boundary, at (a) $\beta=1.3\%$, (b)
  $2.0\%$ and (c) $2.7\%$. Top: intersections with the plane $\zeta=0$ in coordinates that move with the interfaces (black
  lines); blue: islands on rational surfaces that have one in the equilibrium, red: islands opened by the mode. Bottom:
  rotational transform of the field lines and, in grey, that of the equilibrium; a flat part is an island. Dashed blue: the
  resonances $3/11$ and $3/10$ of the equilibrium.}
  \label{fig:qas3islands}
\end{figure*}

Figure~\ref{fig:qas3islands} shows the field lines of $\B+\epsilon\bv$, where $\bv$ is the perturbed field of
the lowest mode and $\epsilon$ is chosen such that the largest displacement of an interface is 3\,mm. The mode of the plasma
boundary opens no islands inside the plasma, since its resonance lies outside. The internal modes reconnect the field on
rational surfaces between $\iota=1/4$ and $5/17$, which is how a tearing mode appears in MRxMHD. The width of an island grows
as the square root of the amplitude, which a linear calculation leaves free: the figure shows where the modes reconnect the
field, but not how large the islands become.

QAS3 is thus predicted to become unstable at $\beta\approx0.9\%$ to a $3/1$ mode of the plasma boundary. The onset of the
internal modes and the size of their islands cannot be predicted yet: they require more regions or pressure steps of finite
width, and a nonlinear calculation of the amplitude (which is beyond the focus of this work).

\section{Conclusion and Future works}\label{sec:conclusion}

We have derived two formulations of the linear stability of MRxMHD equilibria and implemented them in the code MIST. The
discretized second variation of the energy principle gives a symmetric, block-tridiagonal Hessian that converges
exponentially with the polynomial order. The vacuum adds one positive block to it, and a thin resistive wall gives real
growth rates, with one growing mode for each mode that the ideal wall stabilizes. The short-wavelength limit gives an
interface ballooning equation, which reaches mode numbers beyond the Fourier window and shows how a pressure step in
unfavourable curvature drives an interface unstable. With the ${\bf E}\times {\bf B}$ mass the growth rates of a cylinder approach those
of ideal MHD as the number of regions increases. For QAS3 with a net toroidal current MIST and TERPSICHORE find the same external
kink. For QAS3, started from its vacuum field at zero net toroidal current, a
$3/1$ mode of the plasma boundary is predicted to become unstable at $\beta\approx0.9\%$.

To our knowledge, Taylor-relaxed regions impose no parallel Ohm's law, thus MIST has no
resistivity and assumes that the relaxation within a region is fast compared with the evolution of the mode. Near marginal
stability, $\gamma\to0$, this holds for any finite relaxation time. The sign of $\delta^2F$ therefore gives the energetic
threshold of a tearing instability, the analogue of $\Delta'>0$ in the outer region of tearing
theory~\cite{LoizuHudson2019,Kumar2021,Kumar2023}. 

This work also opens several directions given the fact that MIST is differentiable end-to-end. Which are: 
\begin{enumerate}[leftmargin=*,label=(\roman*),itemsep=2pt]
\item \emph{Saturated states.} An unstable mode of MRxMHD points to a neighbouring equilibrium of lower energy, with islands
  or a helical core, which equilibrium codes find directly~\cite{Dennis_PRL}. Its amplitude could be estimated
  from the equilibrium alone, without a nonlinear calculation. An idea to follow is letting $a$ be the amplitude of the unstable $\eta$, and let the
  other displacements follow it at second order. Then
  \begin{gather}
    F(a)=F_0+\frac{\lambda}{2}a^2+\frac{c}{6}a^3+\frac{\kappa}{24}a^4+O(a^5), \nonumber\\
    c=F^{(3)}[\eta^3], \nonumber\\
    \kappa=F^{(4)}[\eta^4]-3\,F^{(3)}[\eta^2]^{\T}H_2^{-1}F^{(3)}[\eta^2] ,\label{eq:landau}
  \end{gather}
  where $F^{(3)}$ and $F^{(4)}$ are the third and the fourth variation of the energy and $H_2$ is the Hessian of the
  displacements that $\eta^2$ drives. These belong to the families $2\nu$ and $0$, so that the
  operator~\eqref{eq:cosine}, with its changes of volume, helicity and pressure, is the one that is needed. The energy of
  a region, minimized over its field at fixed helicity and fluxes, can be written as a differentiable function of the
  geometry of its faces, and automatic differentiation then gives $F^{(3)}$ and $F^{(4)}$ without a new derivation. A shift by
  one field period multiplies $a$ by $e^{2\pi i\nu/N_\mathrm{fp}}$, so that $c=0$ unless $3\nu$ is a multiple of
  $N_\mathrm{fp}$. In a tokamak, and for $N_\mathrm{fp}=5$, the mode then saturates at $a_s^2=-6\lambda/\kappa$ if
  $\kappa>0$. For $N_\mathrm{fp}=3$, as in QAS3 and NCSX, three harmonics of one family couple and $c\ne0$ in general: near
  the marginal point $a_s\approx-2\lambda/c$, a branch that exists on both sides of it, so that equilibria with islands may
  be found below the linear threshold. The island width follows from the perturbed field of section~\ref{sec:qas3} at the
  amplitude $a_s$ instead of an assumed one. Away from the marginal point the branch can be followed by continuation in
  $\beta$, with $H$ as the Jacobian of the force balance.
\item \emph{Marginal points.} With Eqn.~\eqref{eq:dlambda} and the tangent of the equilibrium, $\dd\lambda/\dd\beta$ is known, so
  that the $\beta$ at which $\lambda=0$ can be found by Newton iteration and followed as a profile or the boundary is
  varied, in place of the interpolation used here.
\item \emph{Optimization.} One reverse pass gives the gradient of $\lambda$, and of the ballooning limit Eqn.~\eqref{eq:highn},
  with respect to the boundary and the profiles. Stability to relaxed modes can thus enter stellarator
  optimization~\cite{DESC} as an objective or a constraint, and the uncertainty of measured profiles can be carried to a
  stability margin.
\item \emph{Control.} The matrices of Eqn.~\eqref{eq:K} and Eqn.~\eqref{eq:rates} form a linear model of the wall modes, to which
  sensors and coils can be added for the design of feedback, together with the shape of the wall.
\item \emph{The model.} A resistive layer would give tearing growth rates~\cite{Kumar2023}, and pressure steps of finite
  width would remove the short-wavelength interface modes and connect Eqn.~\eqref{eq:balloon} with the ballooning theory of ideal
  MHD. The comparison with TERPSICHORE is to be extended to many interfaces and to CAS3D~\cite{Schwab1993}, and the
  Galerkin operator to equilibria without stellarator symmetry.
\end{enumerate}

\section*{Acknowledgments}

A.K. thanks David Gates for helpful discussions on MHD stability
in quasi-axisymmetric stellarators. The author gratefully
acknowledges support from the Mathematical Sciences Institute
(MSI) at the Australian National University (ANU) through the
MSI `Kick-start' Postdoctoral Fellowship and the computational
resources provided by MSI for the initial numerical investigations.
Computational resources for this work were provided by the
Stampede3 supercomputer at the Texas Advanced Computing
Center (TACC) under ACCESS allocation PHY260465. The ACCESS
program~\cite{boerner2023access} is supported by the U.S.
National Science Foundation through awards 2138259, 2138286,
2138307, 2137603, and 2138296. Stampede3 is supported by NSF
award 2320757. The author acknowledges the Google Antigravity
Science program for providing access to AI
models used to assist in debugging MIST.
The physical modeling, numerical validation, and interpretation
of the results remain the responsibility of the author.
\section*{Data availability statement}
The MIST source code is openly available under the
Apache License 2.0 at \url{https://github.com/arunav2123/MIST};
the version used in this work (2.5.0) is archived at
\url{https://doi.org/10.5281/zenodo.25784183}. The equilibria,
input files, results and scripts that reproduce all figures and
tables of this paper are openly available at
\url{https://doi.org/10.5281/zenodo.25784478}. The open-source
TERPSICHORE code used for benchmarking is maintained by the Swiss
Plasma Center at EPFL and is available at
\url{https://gitlab.epfl.ch/spc/public/terpsichore}.


\appendix
\makeatletter
\renewcommand\@seccntformat[1]{Appendix \csname the#1\endcsname.\quad}
\makeatother
\counterwithin*{equation}{section}
\renewcommand{\theequation}{\thesection.\arabic{equation}}

\section{The \texorpdfstring{$E\times B$}{E x B} mass}\label{app:exb}
In this appendix, the $E\times B$ mass Eqn.~\eqref{eq:exb} is derived from the kinetic energy of the $E\times B$ drift, and its
relation to ideal MHD is discussed. Let a perturbation vary as $e^{\gamma t}$, with vector potential $\av$, electrostatic
potential $\Phi$, velocity $\mathbf v$ and displacement $\boldsymbol\xi=\mathbf v/\gamma$. The perturbed electric field is
$\mathbf E=-\partial_t\av-\nabla\Phi$. With $\psi=\Phi/\gamma$, the time integral of $\Phi$, it reads
\begin{equation}\label{eq:Efield}
  \mathbf E=-\gamma\,(\av+\nabla\psi) .
\end{equation}
Across the field the plasma obeys the ideal Ohm's law, $\mathbf E_\perp+\mathbf v\times\B=0$, so that
$\mathbf v_\perp=\mathbf E\times\B/B^2$. Along the field no Ohm's law holds: $E_\parallel$ is free, and the field can reconnect
inside a region, as relaxation requires. Neglecting the flow along $\B$, the displacement is
\begin{equation}\label{eq:xiperp}
  \boldsymbol\xi_\perp=\B\times(\av+\nabla\psi)/B^2 .
\end{equation}
For any vector $\mathbf c$, $|\B\times\mathbf c|^2=B^2|\mathbf c_\perp|^2$ with $\mathbf c_\perp=\mathbf c-(\mathbf c\cdot\B)\B/B^2$. The
kinetic energy is, therefore,
\begin{align}
  T={}&\sum_i\frac{\rho_i}2\int_{V_i}|\mathbf v_\perp|^2\,\dd V \nonumber\\
   ={}&\frac{\gamma^2}2\sum_i\rho_i\int_{V_i}\frac{|(\av+\nabla\psi)_\perp|^2}{B^2}\,\dd V .\label{eq:Tkin}
\end{align}
The Lagrangian is $T-\delta^2F$, and $\delta^2F$ depends on $\eta$ alone. Stationarity in $\psi$ is, therefore, stationarity of $T$,
\begin{equation}\label{eq:qn}
  \nabla\cdot\Big[\rho_i\frac{(\av+\nabla\psi)_\perp}{B^2}\Big]=0\ \ \text{in } V_i .
\end{equation}
The polarization current is $\mathbf j_p=(\rho/B^2)\,\partial_t\mathbf E_\perp=-\gamma^2\rho\,(\av+\nabla\psi)_\perp/B^2$, so
that Eqn.~\eqref{eq:qn} is $\nabla\cdot\mathbf j_p=0$, i.e.\ quasi-neutrality. Since $T$ is a positive quadratic form in $\psi$, the
stationary point is the minimum in Eqn.~\eqref{eq:exb}.

An interface moves with the plasma, so that the tangential electric field vanishes in its frame,
$\mathbf E_t+(\mathbf v\times\B)_t=0$. With $\B$ tangential and $\mathbf v\cdot\nv=\gamma\eta$,
$(\mathbf v\times\B)_t=\gamma\eta\,\nv\times\B$, and Eqn.~\eqref{eq:Efield} gives
\begin{equation}\label{eq:psiface}
  (\av+\nabla\psi)_t=\eta\,\nv\times\B\ \ \text{on } S_j ,
\end{equation}
which is the face condition of Eqn.~\eqref{eq:W}. The response of section~\ref{sec:galerkin} is $\av=\eta\,\nv\times\B+\nabla\chi_g$ on a
face, so that Eqn.~\eqref{eq:psiface} sets $\psi=-\chi_g$ there; on a conductor $\psi=0$. The pair of transformations
$\av\to\av+\nabla g$, $\psi\to\psi-g$ leaves $\mathbf E$ and $T$ unchanged, and the mass is, therefore, gauge invariant. It is also
positive definite, including regions with $\mu_i=0$: by Eqn.~\eqref{eq:psiface} the component of $\av+\nabla\psi$ across $\B$ vanishes on
an interface only if $\eta=0$.

For $\av$ in Eqn.~\eqref{eq:Tkin} the response at $\gamma=0$ is taken, which is the one that defines $H$; in other words, the inertia is
assumed not to change the field response. Then $T=\frac12\gamma^2\eta^{\T}M\eta$, and the normal modes obey $H\eta=-\gamma^2M\eta$. In
ideal MHD $E_\parallel=0$ and $\av+\nabla\psi=\boldsymbol\xi\times\B$, so that
$\B\times(\av+\nabla\psi)/B^2=\boldsymbol\xi_\perp$ and Eqn.~\eqref{eq:Tkin} is the perpendicular kinetic energy of ideal MHD. Every
interface imposes Eqn.~\eqref{eq:psiface} where it lies; consequently, at zero pressure the model tends to ideal MHD as the regions
multiply, up to the static response (section~\ref{sec:rates}).

In the discretization, the potential $\psi$ takes the window of $\eta$, padded on each side by six harmonics in $m$ and, unless
the equilibrium is axisymmetric, by three in $\ell$, since the weights of Eqn.~\eqref{eq:Tkin} couple the harmonics and drive $\psi$ outside
the window of $\eta$. Its radial functions are two degrees above those of $\alpha$.

\section{Computational cost}\label{app:cost}
Table~\ref{tab:cost} gives the time of one assembly of $H$ and $M$ and of the solution of Eqn.~\eqref{eq:eig} with the area
mass, in double precision, on 16 threads of a central processing unit (CPU, AMD EPYC 7513) and on one GPU, an NVIDIA A100
or B200 with 80 and 179\,GiB of memory. The functions of the axis region are Eqn.~\eqref{eq:zernike} and $s^{e_m}$. The times are
those of repeated calls: the first call compiles the program, which takes 4 to 78\,s on a GPU. The gain of the
A100 over the CPU grows with the Fourier window, from none at $L=9$ to a factor of 67 at $L=975$ for QAS3; for NCSX in
the window Eqn.~\eqref{eq:ncsxwin}, $L=1794$, it is 53. For QAS3
the B200 is 1.3 to 1.6 times faster than the A100 in the assembly, and for QAS3 2.1 to 2.4 times in the
eigenvalue problem; its peak memory is that of the A100 to within 0.04\,GiB. With twice the elements and four
more functions at the axis, the assembly of QAS3 takes 1.6 to 2.0 times longer, and the eigenvalue problem is
unchanged. Where the blocks of $H$ in Eqn.~\eqref{eq:eig} are assembled one region after the other and the full matrices
are not formed, the memory is that of one region: 2.1\,GiB with $N=12$ and with $N=24$, against
6.0\,GiB for the assembly of the full matrices with $N=12$ and 10.3\,GiB with their eigenvalue problem.

\begin{table*}[!tp]
  \centering\small
  \caption{Time of one assembly of $H$ and $M$ and of the solution of Eqn.~\eqref{eq:eig} ($\lambda$) on the CPU and on the GPUs A100 and B200,
  and peak memory of the A100 in both together, in GiB, for the cylinder of section~\ref{sec:cyl}, the tokamak and the W7-X-like vacuum field of
  section~\ref{sec:tok}, NCSX at $\beta=4.3\%$ and QAS3 at $\beta=2.7\%$. $N_\mathrm{fp}$: field periods; $N$: interfaces, i.e.\ $N$ plasma regions and a vacuum with a free boundary and
  $N+1$ plasma regions with a fixed one; $m$ and $n=n_0+\ell N_\mathrm{fp}$: number and values of the poloidal and toroidal mode
  numbers of the Fourier window Eqn.~\eqref{eq:fourier}, whose product is $L$. Radial functions per harmonic: in the axis region
  and, with $E$ elements of order $q=6$, in every other region; a second line is the same case with twice the elements
  and four more functions at the axis. $H$ and $M$ are formed in full, or as their blocks Eqn.~\eqref{eq:eig}, for which no
  eigenvalue problem is timed. For the cylinder, of major radius $R_0=100$, $n$ lists the axial wavenumbers $k=-n/R_0$.}
  \label{tab:cost}
  \footnotesize\setlength{\tabcolsep}{1.8pt}
  \begin{tabular}{@{}lcccllcccrrrrrr@{}}
    \toprule
     & & & & & & \multicolumn{2}{c}{radial functions} & & \multicolumn{3}{c}{assembly} & \multicolumn{2}{c}{$\lambda$} & \multicolumn{1}{c}{memory}\\
    \cmidrule(lr){7-8}\cmidrule(lr){10-12}\cmidrule(lr){13-14}\cmidrule(l){15-15}
    case & $N_\mathrm{fp}$ & $N$ & boundary & $m$ & $n$ & axis & $Eq+1$ & $H,M$ & CPU & A100 & B200 & A100 & B200 & A100\\
    \midrule
    Cylinder & -- & 2 & free & 3 ($2,3,4$) & 3 ($-1.5,-0.5,0.5$) & 9 & 13 & full & 1.5\,ms & 2.0\,ms & 1.8\,ms & 1.3\,ms & 1.4\,ms & 0.14\\
    Tokamak & 1 & 8 & free & 21 ($-10\ldots10$) & 1 ($1$) & 10 & 13 & full & 9.3\,ms & 2.8\,ms & 2.8\,ms & 2.3\,ms & 2.1\,ms & 0.10\\
    W7-X-like & 5 & 2 & free & 13 ($-6\ldots6$) & 5 ($-9,-4,\ldots,11$) & 9 & 13 & full & 56\,ms & 9.1\,ms & 8.3\,ms & 1.9\,ms & 1.5\,ms & 0.13\\
    NCSX & 3 & 5 & fixed & 17 ($14\ldots30$) & 6 ($8,11,\ldots,23$) & 17 & 19 & full & 241\,ms & 23\,ms & 16\,ms & 6.5\,ms & 5.9\,ms & 0.44\\
     & & & & & & 21 & 37 & full & 426\,ms & 29\,ms & 20\,ms & 6.5\,ms & 6.1\,ms & 0.63\\
    NCSX & 3 & 5 & fixed & 69 ($-12\ldots56$) & 26 ($-22,-19,\ldots,53$) & 17 & 31 & full & 321\,s & 6.1\,s & -- & 1.3\,s & -- & 10.6\\
     & & & & & & 21 & 61 & full & 575\,s & 11\,s & -- & 1.3\,s & -- & 14.4\\
    QAS3 & 3 & 12 & free & 41 ($-20\ldots20$) & 7 ($-8,-5,\ldots,10$) & 15 & 13 & full & 3.8\,s & 231\,ms & 176\,ms & 138\,ms & 65\,ms & 1.2\\
     & & & & & & 19 & 25 & full & 6.2\,s & 416\,ms & 314\,ms & 137\,ms & 65\,ms & 1.6\\
    QAS3 & 3 & 12 & free & 65 ($-32\ldots32$) & 15 ($-20,-17,\ldots,22$) & 17 & 13 & full & 122\,s & 1.8\,s & 1.2\,s & 2.6\,s & 1.1\,s & 10.3\\
     & & & & & & 21 & 25 & full & 244\,s & 3.5\,s & 2.2\,s & 2.6\,s & 1.1\,s & 10.3\\
     & & & & & & 17 & 13 & blocks & 142\,s & 2.7\,s & 1.9\,s & -- & -- & 2.1\\
    QAS3 & 3 & 24 & free & 65 ($-32\ldots32$) & 15 ($-20,-17,\ldots,22$) & 17 & 13 & blocks & 255\,s & 5.0\,s & 3.4\,s & -- & -- & 2.1\\
    \bottomrule
  \end{tabular}
\end{table*}

\bibliographystyle{unsrt}
\bibliography{references}

@article{Klinger2017,
  author = {Klinger, T. and others},
  title = {Performance and properties of the first plasmas of {Wendelstein 7-X}},
  year = {2017},
  journal = {Plasma Phys. Control. Fusion},
  volume = {59},
  pages = {014018},
  doi = {10.1088/0741-3335/59/1/014018}
}

@article{Zarnstorff2001,
  author = {Zarnstorff, M. C. and others},
  title = {Physics of the compact advanced stellarator {NCSX}},
  year = {2001},
  journal = {Plasma Phys. Control. Fusion},
  volume = {43},
  pages = {A237},
  doi = {10.1088/0741-3335/43/12A/318}
}

@article{Schwab1993,
  author = {Schwab, C.},
  title = {Ideal magnetohydrodynamics: Global mode analysis of three-dimensional plasma configurations},
  year = {1993},
  journal = {Phys. Fluids B},
  volume = {5},
  pages = {3195},
  doi = {10.1063/1.860656}
}

@article{Nuehrenberg2021,
  author = {N{\"u}hrenberg, C.},
  title = {Ideal magnetohydrodynamic stability in stellarators with subsonic equilibrium flow},
  year = {2021},
  journal = {Plasma Phys. Control. Fusion},
  volume = {63},
  pages = {125035},
  doi = {10.1088/1361-6587/ac35ef}
}

@incollection{Anderson1990,
  author = {Anderson, D. V. and Cooper, W. A. and Gruber, R. and Merazzi, S. and Schwenn, U.},
  title = {{TERPSICHORE}: A Three-Dimensional Ideal Magnetohydrodynamic Stability Program},
  year = {1990},
  booktitle = {Scientific Computing on Supercomputers II},
  editor = {Devreese, J. T. and Van Camp, P. E.},
  address = {Boston, MA},
  publisher = {Springer},
  pages = {159},
  doi = {10.1007/978-1-4613-0659-7_8}
}

@article{BrunoLaurence1996,
  author = {Bruno, O. P. and Laurence, P.},
  title = {Existence of three-dimensional toroidal {MHD} equilibria with nonconstant pressure},
  year = {1996},
  journal = {Commun. Pure Appl. Math.},
  volume = {49},
  pages = {717},
  doi = {10.1002/(SICI)1097-0312(199607)49:7<717::AID-CPA3>3.0.CO;2-C}
}

@article{Hole2006,
  author = {Hole, M. J. and Hudson, S. R. and Dewar, R. L.},
  title = {Stepped pressure profile equilibria in cylindrical plasmas via partial {Taylor} relaxation},
  year = {2006},
  journal = {J. Plasma Phys.},
  volume = {72},
  pages = {1167},
  doi = {10.1017/S0022377806005861}
}

@article{Hudson2012,
  author = {Hudson, S. R. and Dewar, R. L. and Dennis, G. and Hole, M. J. and McGann, M. and von Nessi, G. and Lazerson, S.},
  title = {Computation of multi-region relaxed magnetohydrodynamic equilibria},
  year = {2012},
  journal = {Phys. Plasmas},
  volume = {19},
  pages = {112502},
  doi = {10.1063/1.4765691}
}

@article{Dewar2015,
  author = {Dewar, R. L. and Yoshida, Z. and Bhattacharjee, A. and Hudson, S. R.},
  title = {Variational formulation of relaxed and multi-region relaxed magnetohydrodynamics},
  year = {2015},
  journal = {J. Plasma Phys.},
  volume = {81},
  pages = {515810604},
  doi = {10.1017/S0022377815001336}
}

@article{Taylor1974,
  author = {Taylor, J. B.},
  title = {Relaxation of Toroidal Plasma and Generation of Reverse Magnetic Fields},
  year = {1974},
  journal = {Phys. Rev. Lett.},
  volume = {33},
  pages = {1139},
  doi = {10.1103/PhysRevLett.33.1139}
}

@article{Dennis2013,
  author = {Dennis, G. R. and Hudson, S. R. and Dewar, R. L. and Hole, M. J.},
  title = {The infinite interface limit of multiple-region relaxed magnetohydrodynamics},
  year = {2013},
  journal = {Phys. Plasmas},
  volume = {20},
  pages = {032509},
  doi = {10.1063/1.4795739}
}

@article{Hudson2020,
  author = {Hudson, S. R. and Loizu, J. and Zhu, C. and Qu, Z. S. and N{\"u}hrenberg, C. and Lazerson, S. and Smiet, C. B. and Hole, M. J.},
  title = {Free-boundary {MRxMHD} equilibrium calculations using the stepped-pressure equilibrium code},
  year = {2020},
  journal = {Plasma Phys. Control. Fusion},
  volume = {62},
  pages = {084002},
  doi = {10.1088/1361-6587/ab9a61}
}

@misc{Balkovic2026,
  author = {Balkovic, E. and Loizu, J. and Lanti, E. and Smiet, C. and Lazzati, C. and Ramasamy, R. and Goodman, A. and Geiger, J. and Graves, J. P.},
  title = {{SPECTRE}: A robust solver for {3D} equilibria with arbitrary topology},
  year = {2026},
  howpublished = {arXiv:2607.27135},
  eprint = {2607.27135},
  archivePrefix = {arXiv},
  doi = {10.48550/arXiv.2607.27135}
}

@article{BFKK1958,
  author = {Bernstein, I. B. and Frieman, E. A. and Kruskal, M. D. and Kulsrud, R. M.},
  title = {An energy principle for hydromagnetic stability problems},
  year = {1958},
  journal = {Proc. R. Soc. A},
  volume = {244},
  pages = {17},
  doi = {10.1098/rspa.1958.0023}
}

@article{Spies2001,
  author = {Spies, G. O. and Lortz, D. and Kaiser, R.},
  title = {Relaxed plasma-vacuum systems},
  year = {2001},
  journal = {Phys. Plasmas},
  volume = {8},
  pages = {3652},
  doi = {10.1063/1.1383286}
}

@article{Hole2007,
  author = {Hole, M. J. and Hudson, S. R. and Dewar, R. L.},
  title = {Equilibria and stability in partially relaxed plasma--vacuum systems},
  year = {2007},
  journal = {Nucl. Fusion},
  volume = {47},
  pages = {746},
  doi = {10.1088/0029-5515/47/8/004}
}

@article{Kumar2022,
  author = {Kumar, A. and others},
  title = {Nature of ideal {MHD} instabilities as described by multi-region relaxed {MHD}},
  year = {2022},
  journal = {Plasma Phys. Control. Fusion},
  volume = {64},
  pages = {065001},
  doi = {10.1088/1361-6587/ac53ee}
}

@article{LoizuHudson2019,
  author = {Loizu, J. and Hudson, S. R.},
  title = {Multi-region relaxed magnetohydrodynamic stability of a current sheet},
  year = {2019},
  journal = {Phys. Plasmas},
  volume = {26},
  pages = {030702},
  doi = {10.1063/1.5091765}
}

@article{Kumar2021,
  author = {Kumar, A. and Qu, Z. and Hole, M. J. and Wright, A. M. and Loizu, J. and Hudson, S. R. and Baillod, A. and Dewar, R. L. and Ferraro, N. M.},
  title = {Computation of linear {MHD} instabilities with the multi-region relaxed {MHD} energy principle},
  year = {2021},
  journal = {Plasma Phys. Control. Fusion},
  volume = {63},
  pages = {045006},
  doi = {10.1088/1361-6587/abdbd0}
}

@article{Kumar2023,
  author = {Kumar, A. and Loizu, J. and Hole, M. J. and Qu, Z. S. and Hudson, S. R. and Dewar, R. L.},
  title = {On the relationship between the multi-region relaxed variational principle and resistive inner-layer theory},
  year = {2023},
  journal = {Plasma Phys. Control. Fusion},
  volume = {65},
  pages = {075004},
  doi = {10.1088/1361-6587/acc96e}
}

@book{Canuto2006,
  author = {Canuto, C. and Hussaini, M. Y. and Quarteroni, A. and Zang, T. A.},
  year = {2006},
  title = {{Spectral Methods: Fundamentals in Single Domains}},
  address = {Berlin},
  publisher = {Springer},
  doi = {10.1007/978-3-540-30726-6}
}

@article{Velasco2026,
  author = {Velasco, J. L. and Calvo, I. and Garc{\'i}a-Rega{\~n}a, J. M.},
  title = {Control of the bootstrap current in approximately quasi-axisymmetric magnetic fields},
  journal = {Phys. Rev. E},
  year = {2026},
  volume = {114},
  number = {5},
  pages = {055208},
  doi = {10.1103/wtg3-5jdv}
}

@article{vanHam2025,
  author = {van Ham, L. and Lazerson, S. A. and Schmitt, J. C. and Lee, B. F. and
            Beurskens, M. and Brunner, K. J. and Chaudhary, N. and Fuchert, G. and
            Geiger, J. and Hirsch, M. and Knauer, J. and Langenberg, A. and
            Oosterbeek, J. W. and Pablant, N. and Pasch, E. and Rahbarnia, K. and
            Weir, G. and {the W7-X Team}},
  title = {Modeling resistive-inductive evolution of currents in {Wendelstein 7-X}},
  journal = {Nucl. Fusion},
  year = {2025},
  volume = {65},
  number = {3},
  pages = {036001},
  doi = {10.1088/1741-4326/adaed3}
}

@article{Jakubowski2021,
  author = {Jakubowski, M. and Endler, M. and Feng, Y. and Gao, Y. and Killer, C. and
            K{\"o}nig, R. and Krychowiak, M. and Perseo, V. and Reimold, F. and
            Schmitz, O. and Pedersen, T. S. and Brezinsek, S. and Dinklage, A. and
            Drewelow, P. and Niemann, H. and Otte, M. and Gruca, M. and Hammond, K. and
            Kremeyer, T. and Kubkowska, M. and Jab{\l}o{\'n}ski, S. and Pandey, A. and
            Wurden, G. and Zhang, D. and Bozhenkov, S. and B{\"o}ckenhoff, D. and
            Dhard, C. P. and Baldzuhn, J. and Gradic, D. and Effenberg, F. and
            Kornejew, P. and Lazerson, S. and Lore, J. and Naujoks, D. and
            {Puig Sitjes}, A. and Schlisio, G. and {\'S}l{\c e}czka, M. and
            Wenzel, U. and Winters, V.},
  title = {Overview of the results from divertor experiments with attached and detached plasmas at {Wendelstein 7-X} and their implications for steady-state operation},
  journal = {Nucl. Fusion},
  year = {2021},
  volume = {61},
  number = {10},
  pages = {106003},
  doi = {10.1088/1741-4326/ac1b68}
}

@article{Okamoto2021,
  author = {Okamoto, M. and Tomita, H. and Watanabe, K. Y. and Sato, M. and
            Takemura, Y. and Sakakibara, S. and Ida, K. and Yoshinuma, M. and
            {LHD Experiment Group}},
  title = {Linear {MHD} analyses of locked-mode-like instabilities in {LHD}},
  journal = {Nucl. Fusion},
  year = {2021},
  volume = {61},
  number = {4},
  pages = {046005},
  doi = {10.1088/1741-4326/abd7ba}
}

@article{Wolf2019W7X,
  author = {Wolf, R. C. and Bozhenkov, S. and Dinklage, A. and Fuchert, G. and
            Kazakov, Y. O. and Laqua, H. P. and Marsen, S. and Marushchenko, N. B. and
            Stange, T. and Zanini, M. and Abramovic, I. and Alonso, A. and
            Baldzuhn, J. and Beurskens, M. and Beidler, C. D. and Braune, H. and
            Brunner, K. and Chaudhary, N. and Damm, H. and Drewelow, P. and
            Gantenbein, G. and Gao, Yu. and Geiger, J. and Hirsch, M. and
            H{\"o}fel, U. and Jakubowski, M. and Jelonnek, J. and Jensen, T. and
            Kasparek, W. and Knauer, J. and Korsholm, S. B. and Langenberg, A. and
            Lechte, C. and Leipold, F. and {Trimino Mora}, H. and Neuner, U. and
            Nielsen, S. K. and Moseev, D. and Oosterbeek, H. and Pablant, N. and
            Pasch, E. and Plaum, B. and {Sunn Pedersen}, T. and {Puig Sitjes}, A. and
            Rahbarnia, K. and Rasmussen, J. and Salewski, M. and Schilling, J. and
            Scott, E. and Stejner, M. and Thomsen, H. and Thumm, M. and Turkin, Y. and
            Wilde, F. and {the Wendelstein 7-X Team}},
  title = {Electron-cyclotron-resonance heating in {Wendelstein 7-X}: A versatile heating and current-drive method and a tool for in-depth physics studies},
  journal = {Plasma Phys. Control. Fusion},
  year = {2019},
  volume = {61},
  number = {1},
  pages = {014037},
  doi = {10.1088/1361-6587/aaeab2}
}

@article{Schmitt2025,
  author = {Schmitt, J. C. and Anderson, D. T. and Andrew, E. C. and Bader, A. and
            {Camacho Mata}, K. and Canik, J. M. and Carbajal, L. and Cerfon, A. and
            Cooper, W. A. and Davila, N. M. and Dorland, W. D. and Duff, J. M. and
            Guttenfelder, W. and Hegna, C. C. and Huet, D. P. and Landreman, M. and
            {Le Bars}, G. and Malkus, A. and Mandell, N. R. and Medasani, B. and
            Morrissey, J. and Pedersen, T. S. and Sinha, P. and Singh, L. and
            Suzuki, Y. and Varela, J. and Willis, K.},
  title = {Magnetohydrodynamic equilibrium and stability properties of the {Infinity Two} fusion pilot plant},
  journal = {J. Plasma Phys.},
  year = {2025},
  volume = {91},
  pages = {E88},
  doi = {10.1017/S0022377825000406}
}

@article{NUHRENBERG1986129,
title = {Stable stellarators with medium $\beta$ and aspect ratio},
journal = {Physics Letters A},
volume = {114},
number = {3},
pages = {129-132},
year = {1986},
issn = {0375-9601},
doi = {https://doi.org/10.1016/0375-9601(86)90539-6},
url = {https://www.sciencedirect.com/science/article/pii/0375960186905396},
author = {J. Nührenberg and R. Zille}
}

@article{TakemuraWatanabe2026,
  author = {Takemura, Y. and Watanabe, K.},
  title = {Parity transition of {MHD} instabilities in {LHD} experiments},
  journal = {J. Fusion Energy},
  year = {2026},
  volume = {45},
  pages = {13},
  doi = {10.1007/s10894-026-00558-y}
}

@inproceedings{boerner2023access,
  author    = {Boerner, Timothy J. and Deems, Stephen and
               Furlani, Thomas R. and Knuth, Shelley L. and
               Towns, John},
  title     = {{ACCESS}: Advancing Innovation: NSF's Advanced
               Cyberinfrastructure Coordination Ecosystem:
               Services \& Support},
  booktitle = {Practice and Experience in Advanced Research
               Computing (PEARC '23)},
  year      = {2023},
  doi       = {10.1145/3569951.3597559}
}

@book{KarniadakisSherwin2005,
  author = {Karniadakis, G. E. and Sherwin, S. J.},
  year = {2005},
  title = {{Spectral/hp Element Methods for Computational Fluid Dynamics}},
  address = {Oxford},
  publisher = {Oxford University Press},
  edition = {2nd},
  doi = {10.1093/acprof:oso/9780198528692.001.0001}
}

@misc{JAX,
  author = {Bradbury, J. and others},
  year = {2018},
  title = {{JAX}: composable transformations of {Python+NumPy} programs},
  howpublished = {\texttt{github.com/jax-ml/jax}},
  url = {https://github.com/jax-ml/jax}
}

@article{DESC,
  author = {Dudt, D. W. and Conlin, R. and Panici, D. and Kolemen, E.},
  title = {The {DESC} stellarator code suite. Part 3. Quasi-symmetry optimization},
  year = {2023},
  journal = {J. Plasma Phys.},
  volume = {89},
  pages = {955890201},
  doi = {10.1017/S0022377823000235}
}

@misc{TORAX,
  author = {Citrin, J. and others},
  title = {{TORAX}: A Fast and Differentiable Tokamak Transport Simulator in {JAX}},
  year = {2024},
  howpublished = {arXiv:2406.06718},
  eprint = {2406.06718},
  archivePrefix = {arXiv},
  doi = {10.48550/arXiv.2406.06718}
}

@misc{POPSIM,
  author = {Wang, A. M. and others},
  title = {Technical Aspects of Plasma Operational Simulation ({POPSIM}): A Framework for Data-Driven Simulation and Control},
  year = {2025},
  howpublished = {arXiv:2509.10244},
  eprint = {2509.10244},
  archivePrefix = {arXiv},
  doi = {10.48550/arXiv.2509.10244}
}

@book{Freidberg2014,
  author = {Freidberg, J. P.},
  year = {2014},
  title = {{Ideal MHD}},
  address = {Cambridge},
  publisher = {Cambridge University Press},
  doi = {10.1017/CBO9780511795046}
}

@article{CHT1978,
  author = {Connor, J. W. and Hastie, R. J. and Taylor, J. B.},
  title = {Shear, Periodicity, and Plasma Ballooning Modes},
  year = {1978},
  journal = {Phys. Rev. Lett.},
  volume = {40},
  pages = {396},
  doi = {10.1103/PhysRevLett.40.396}
}

@article{Dewar1983,
  author = {Dewar, R. L. and Glasser, A. H.},
  title = {Ballooning mode spectrum in general toroidal systems},
  year = {1983},
  journal = {Phys. Fluids},
  volume = {26},
  pages = {3038},
  doi = {10.1063/1.864028}
}

@article{Sanchez2000,
  author = {Sanchez, R. and Hirshman, S. P. and Whitson, J. C. and Ware, A. S.},
  title = {{COBRA}: An Optimized Code for Fast Analysis of Ideal Ballooning Stability of Three-Dimensional Magnetic Equilibria},
  year = {2000},
  journal = {J. Comput. Phys.},
  volume = {161},
  pages = {576},
  doi = {10.1006/jcph.2000.6514}
}

@article{BoydYu2011,
  author = {Boyd, J. P. and Yu, F.},
  title = {Comparing seven spectral methods for interpolation and for solving the {Poisson} equation in a disk: {Zernike} polynomials, {Logan--Shepp} ridge polynomials, {Chebyshev--Fourier} series, cylindrical {Robert} functions, {Bessel--Fourier} expansions, square-to-disk conformal mapping and radial basis functions},
  year = {2011},
  journal = {J. Comput. Phys.},
  volume = {230},
  pages = {1408},
  doi = {10.1016/j.jcp.2010.11.011}
}

@article{Chance1997,
  author = {Chance, M. S.},
  title = {Vacuum calculations in azimuthally symmetric geometry},
  year = {1997},
  journal = {Phys. Plasmas},
  volume = {4},
  pages = {2161},
  doi = {10.1063/1.872380}
}

@article{HaneyFreidberg1989,
  author = {Haney, S. W. and Freidberg, J. P.},
  title = {Variational methods for studying tokamak stability in the presence of a thin resistive wall},
  year = {1989},
  journal = {Phys. Fluids B},
  volume = {1},
  pages = {1637},
  doi = {10.1063/1.858941}
}

@article{ChuOkabayashi2010,
  author = {Chu, M. S. and Okabayashi, M.},
  title = {Stabilization of the external kink and the resistive wall mode},
  year = {2010},
  journal = {Plasma Phys. Control. Fusion},
  volume = {52},
  pages = {123001},
  doi = {10.1088/0741-3335/52/12/123001}
}

@article{KaiserUecker2004,
  author = {Kaiser, R. and Uecker, H.},
  title = {Relaxed plasma--vacuum states in cylinders},
  year = {2004},
  journal = {Q. J. Mech. Appl. Math.},
  volume = {57},
  pages = {1},
  doi = {10.1093/qjmam/57.1.1}
}

@article{Hole2009,
  author = {Hole, M. J. and Mills, R. and Hudson, S. R. and Dewar, R. L.},
  title = {Relaxed {MHD} states of a multiple region plasma},
  year = {2009},
  journal = {Nucl. Fusion},
  volume = {49},
  pages = {065019},
  doi = {10.1088/0029-5515/49/6/065019}
}

@article{ChandrasekharKendall1957,
  author = {Chandrasekhar, S. and Kendall, P. C.},
  title = {On Force-Free Magnetic Fields},
  year = {1957},
  journal = {Astrophys. J.},
  volume = {126},
  pages = {457},
  doi = {10.1086/146413}
}

@article{Garabedian2000,
  author = {Garabedian, P. R.},
  title = {Configurations for a proof of principle stellarator experiment},
  year = {2000},
  journal = {Proc. Natl Acad. Sci. USA},
  volume = {97},
  pages = {972},
  doi = {10.1073/pnas.97.3.972}
}

@article{Garabedian2002,
  author = {Garabedian, P. R.},
  title = {Three-dimensional codes to design stellarators},
  year = {2002},
  journal = {Phys. Plasmas},
  volume = {9},
  pages = {137},
  doi = {10.1063/1.1419252}
}

@article{Boozer1981,
  author = {Boozer, A. H.},
  title = {Plasma equilibrium with rational magnetic surfaces},
  year = {1981},
  journal = {Phys. Fluids},
  volume = {24},
  pages = {1999},
  doi = {10.1063/1.863297}
}

@article{Dennis_PRL,
  title = {Minimally Constrained Model of Self-Organized Helical States in Reversed-Field Pinches},
  author = {Dennis, G. R. and Hudson, S. R. and Terranova, D. and Franz, P. and Dewar, R. L. and Hole, M. J.},
  journal = {Phys. Rev. Lett.},
  volume = {111},
  issue = {5},
  pages = {055003},
  numpages = {5},
  year = {2013},
  month = {Jul},
  publisher = {American Physical Society},
  doi = {10.1103/PhysRevLett.111.055003},
  url = {https://link.aps.org/doi/10.1103/PhysRevLett.111.055003},
}

\end{document}